\documentclass[journal]{IEEEtran}
\usepackage{amsmath,amsfonts}
\usepackage{amssymb}
\usepackage[ruled,vlined,linesnumbered]{algorithm2e}
\SetAlFnt{\small\upshape}
\SetAlCapFnt{\small}
\SetAlCapNameFnt{\small}
\usepackage{array}
\usepackage[caption=false,font=footnotesize,labelformat=simple]{subfig}

\usepackage{textcomp}
\usepackage{stfloats}
\usepackage{url}
\usepackage{xurl}
\usepackage{graphicx}
\usepackage{cite}
\usepackage{bbm}
\usepackage{booktabs}
\usepackage{multirow}
\usepackage{setspace}
\usepackage{needspace}
\begin{document}
\flushbottom

\title{Joint Antenna Selection and Digital Beamforming for Near-Field XL-MIMO: Visibility-Region-Guided Optimization and Graph Neural Networks}

\author{Gabriel Selorm Kobla Awumee, Seraphin F. Kimaryo, Thuan Van Le, and Kyungchun Lee,~\IEEEmembership{Senior Member,~IEEE}
\thanks{This work was supported in part by the Basic Science Research Program through the National Research Foundation of Korea (NRF) funded by the Ministry of Education under Grant RS-2019-NR040071 and in part by the NRF grant funded by the Korean Government (Ministry of Science and ICT) (RS-2025-21812978).} \thanks{G. S. K. Awumee, S. F. Kimaryo, and K. Lee are with the
Department of Electrical and Information Engineering and the Research
Center for Electrical and Information Technology, Seoul National
University of Science and Technology, Seoul 01811, Republic of Korea
(e-mail: sgawumee@g.seoultech.ac.kr; seraphin@seoultech.ac.kr; kclee@seoultech.ac.kr; ).} \thanks{T. V. Le is with the Faculty of Electrical and Electronic
Engineering, Phenikaa School of Engineering, Phenikaa University,
Hanoi 12116, Vietnam (e-mail: thuan.levan@phenikaa-uni.edu.vn).}}

\maketitle

\begin{abstract}
This work investigates joint antenna selection and digital beamforming
for multiuser near-field extremely large-scale multiple-input
multiple-output (XL-MIMO) systems with spatially nonstationary
channels. We first develop a
visibility-region-guided sparse optimization (VRSO) method that exploits
path-wise visibility information to reduce the antenna candidate set and
then applies sparsity-promoting weighted minimum mean-square error
(WMMSE) optimization for joint antenna selection and digital precoding.
We further propose a fully unsupervised graph neural network (GNN)
framework that consists of an antenna-selection network operating on a
local antenna graph defined by the array geometry and a digital
beamforming network with feedback-based precoder refinement. Shared graph
operations and a user-domain beamforming representation allow each
trained model, for a fixed number of refinement blocks, to operate with
different numbers of users and selected antennas without changing the
learned parameter dimensions. Numerical results show that VRSO generally
outperforms the conventional selected-array benchmarks, particularly
when only a small fraction of the array is activated. The learning-based scheme achieves competitive sum rates with low online
computational cost, offering a favorable performance--complexity tradeoff
for near-field XL-MIMO systems.
\end{abstract}


\section{Introduction}

\IEEEPARstart{T}{he} commercial rollout of fifth-generation (5G) wireless networks has accelerated research toward sixth-generation (6G) wireless systems. 6G is expected to incorporate technologies such as extremely large-scale antenna arrays (ELAAs), terahertz (THz) communications, and advanced antenna architectures \cite{dang2020,zhang2019,bjornson2019,liu2021}. Among these technologies, ELAAs have emerged as a promising evolution of massive multiple-input multiple-output (MIMO), leading to extremely large-scale MIMO (XL-MIMO) systems with hundreds or thousands of antenna elements distributed over large physical apertures \cite{xu2025distributed}. Such arrays can provide substantial spatial multiplexing, interference suppression, and spectral-efficiency gains. At the same time, they introduce significant challenges, including increased hardware complexity, high-dimensional signal processing, spatial nonstationarity, and near-field spherical-wave propagation \cite{cui2022near,ye2024extremely,sharma2024mini}. Consequently, conventional far-field signal-processing techniques may become inadequate, motivating channel models and transmission strategies tailored to the near-field regime \cite{Pizzo2022Fourier,Wang2023XL_MIMO}.

A major practical challenge in XL-MIMO systems is the cost and complexity of connecting every antenna to a dedicated radio-frequency (RF) chain. Hybrid beamforming has therefore been introduced to reduce the number of RF chains, but it may still require extensive phase-shifter networks and associated RF hardware \cite{sohrabi2017hybrid,11165760,Elbir,8425998}. Antenna selection (AS) provides a simpler alternative by activating only a subset of the available antennas \cite{Elbir,8425998,Gao2025}. This is particularly attractive in XL-MIMO because spatial nonstationarity and user-dependent visibility regions (VRs) cause different portions of the array to contribute unequally to different users \cite{9170651,Wang2024}. By exploiting this spatial structure, AS can reduce the number of active RF chains and the associated hardware and signal-processing burden while retaining much of the full-array achievable-rate performance \cite{Marinello2020,9435098}.
Once the active antennas are fixed, beamforming is performed over the
reduced array to allocate the transmit power and manage interference
among the users. In large-array and near-field systems, beamforming
design must balance achievable-rate performance and computational
complexity, since the increased antenna dimension and spatial
nonstationarity make signal processing more demanding
\cite{9777870,Yang2025NFHBF}. Low-complexity schemes such as
maximum-ratio transmission (MRT) and regularized zero forcing (RZF) can
provide simple beamforming solutions, whereas the weighted minimum
mean-square error (WMMSE) algorithm offers more effective multiuser
interference management through iterative updates
\cite{Shi2011WMMSE}. However, the repeated matrix operations required by
WMMSE increase the computational burden as the number of active antennas
grows. This issue is particularly important in XL-MIMO, where antenna
selection and beamforming must be designed jointly while maintaining a
favorable performance--complexity tradeoff.

Joint antenna-selection and precoding methods have therefore received increasing attention \cite{Bae2024,Wang2025}. Existing joint optimization-based approaches include generalized power iteration \cite{Bae2024}, successive convex optimization \cite{VU}, branch-and-bound methods \cite{Shrestha2023}, and group-sparse formulations in which a sparsity-promoting penalty on the rows of a full-dimensional precoder makes its nonzero-row pattern identify the active antenna set \cite{8425998}. Although these approaches can provide strong achievable-rate performance, their iterative computational cost can become substantial as the antenna dimension increases.
To reduce the online computational burden, deep learning has emerged as an alternative for learning the mapping from channel state information (CSI) to resource-allocation decisions through offline training \cite{Wang2025,Elbir}. Supervised methods rely on optimization-generated labels \cite{khalid,Elbir,VU}, which can require computationally expensive offline dataset generation, whereas unsupervised methods directly optimize communication objectives without explicit antenna-selection or precoder labels \cite{Liu2022,10430085}. Nevertheless, many of these models rely on fixed-dimensional system representations. Graph neural networks (GNNs), in contrast, are particularly attractive because shared message-passing parameters can operate on graphs of different sizes without changing the learned parameter dimensions \cite{10430085,Shrestha2023}.

Despite these advances, joint antenna selection and beamforming remain
challenging in XL-MIMO systems because of the computational cost of
iterative optimization and the limited treatment of near-field
propagation in many learning-based designs.
Liu \textit{et al.}~\cite{Liu2022} proposed phased unsupervised learning
for joint antenna selection and hybrid beamforming, but reported
performance degradation at high signal-to-noise ratio (SNR) in the
multiuser setting. Shrestha \textit{et al.}~\cite{Shrestha2023}
used a GNN to accelerate branch-and-bound and accommodate varying
problem sizes, although the final solution still requires iterative
optimization. In the near-field regime,
Gao \textit{et al.}~\cite{Gao2025} used distributed multi-agent
reinforcement learning for subarray selection and beamforming in an
ELAA-based integrated sensing and communications (ISAC) system with
spatially nonstationary channels.
For mixed-field communications,
Liu \textit{et al.}~\cite{Liu2026MixedField} jointly optimized antenna
selection and power allocation to suppress near--far interference,
with the analog beamforming prescribed by MRT.
Li \textit{et al.}~\cite{Li2026Hybrid} developed a complex-valued
learning framework for near- and far-field hybrid beamforming,
using a variant-MMSE objective to stabilize training and supporting
both CSI-based and pilot-based designs, but without jointly considering
antenna selection.

Motivated by these observations, we study joint antenna
selection and digital beamforming for near-field XL-MIMO systems
with spatially nonstationary channels. Since different
propagation paths are visible to different parts of the array,
the selected antennas determine both the channel gains and the
multiuser interference. We develop two complementary approaches
to account for this coupling. Visibility-region-guided sparse optimization (VRSO) uses path-wise VR information
to reduce the antenna candidate set and jointly optimize antenna
selection and precoding. The antenna-selection network (ASelNet) and digital beamforming network (DBFNet) use a local antenna graph
to capture spatial channel variation, followed by a user graph
that refines the precoder using feedback on the resulting
multiuser interference. Each component is thus tailored to the
visibility-region structure of near-field XL-MIMO channels: path-wise
VR information guides the sparse optimization, the local antenna graph
follows the spatially correlated VRs on the UPA, and the user-domain
coefficients with feedback-driven refinement address the residual
multiuser interference after antenna selection.

The main contributions of this work are summarized as follows:
\begin{itemize}

\item We develop a VRSO framework for joint antenna selection and digital
beamforming in near-field XL-MIMO. We first compute an
antenna score using per-user-normalized path powers and path-wise
VR information. These scores reduce the antenna candidate set
and the subsequent optimization complexity. Over this set, we
combine majorization--minimization (MM) with WMMSE optimization to promote row sparsity
in the digital precoder, where each row corresponds to an antenna.

\item We also propose a fully unsupervised GNN framework comprising
ASelNet and DBFNet. ASelNet extracts antenna features from the
instantaneous CSI and processes them through gated message passing
on a local graph defined by the uniform planar array (UPA) geometry.

\item We design DBFNet to predict a $K\times K$ user-domain
coefficient matrix and construct the digital precoder from these
coefficients and the selected channel. Each refinement block uses
the desired-signal, interference, and signal-to-interference-plus-noise ratio (SINR) levels produced by the
current precoder to update the coefficients. For a fixed number of refinement blocks,
the same trained model can operate with different numbers of users
and selected antennas without changing the dimensions of its
learned parameters.

\item Building on this architecture, we develop a
two-stage unsupervised training strategy that directly
maximizes the achievable sum rate. ASelNet is first trained using
RZF to evaluate the selected antennas. Its parameters are then
fixed, and DBFNet is trained on the selected channels.

\end{itemize}

\subsection{Notation}
Boldface lowercase and uppercase letters denote vectors and matrices,
respectively. The operators $(\cdot)^T$, $(\cdot)^H$,
and $(\cdot)^*$ denote transpose, Hermitian transpose, and complex
conjugation, respectively. For a matrix $\mathbf X$, $[\mathbf X]_{i,j}$
denotes its $(i,j)$-th entry and $\mathbf X_{:,j}$ denotes its $j$-th
column. The symbols $\|\cdot\|_2$ and $\|\cdot\|_F$ denote the
Euclidean and Frobenius norms, while $\|\mathbf X\|_{2,0}$ denotes the
number of nonzero rows of $\mathbf X$. For a complex scalar $x$,
$|x|$ and $\arg(x)$ denote its magnitude and phase, and $\Re\{x\}$ and
$\Im\{x\}$ denote its real and imaginary parts, respectively. The
operators $\operatorname{Tr}(\cdot)$, $\operatorname{diag}(\cdot)$, and
$\mathbb E\{\cdot\}$ denote the trace, diagonal-matrix construction,
and expectation, respectively. The matrix $\mathbf I_n$ denotes the
$n\times n$ identity matrix, $\mathbf 1$ denotes the all-ones vector of
appropriate dimension, $\odot$ denotes elementwise multiplication, and
$[\mathbf a;\mathbf b]$ denotes the vertical concatenation of vectors
$\mathbf a$ and $\mathbf b$. The notation $|\mathcal A|$ denotes the
cardinality of a set $\mathcal A$, and $\mathcal U(a,b)$ denotes the
uniform distribution over the interval $(a,b)$. The indicator
$\mathbbm{1}\{\cdot\}$ equals one when its argument is true and zero
otherwise, and $\operatorname{Top}_r(\cdot)$ returns the indices of the
$r$ largest entries of its argument. The functions
$\operatorname{sigm}(\cdot)$, $\operatorname{GELU}(\cdot)$, and
$\operatorname{LN}(\cdot)$ denote the sigmoid function, the Gaussian
error linear unit, and layer normalization, respectively, where the
first two are applied elementwise. Finally,
$\operatorname{clip}_{[a,b]}(\cdot)$ limits its argument to the
interval $[a,b]$, and $\operatorname{sg}(\cdot)$ denotes the
stop-gradient operator, which acts as the identity in the forward pass
and blocks gradients in the backward pass.

\section{System Model and Problem Formulation}
\label{sec:system_model}

\subsection{System Model}
\label{sec:systemmodel}

\begin{figure}[!t]
\centering
\includegraphics[width=0.75\columnwidth]{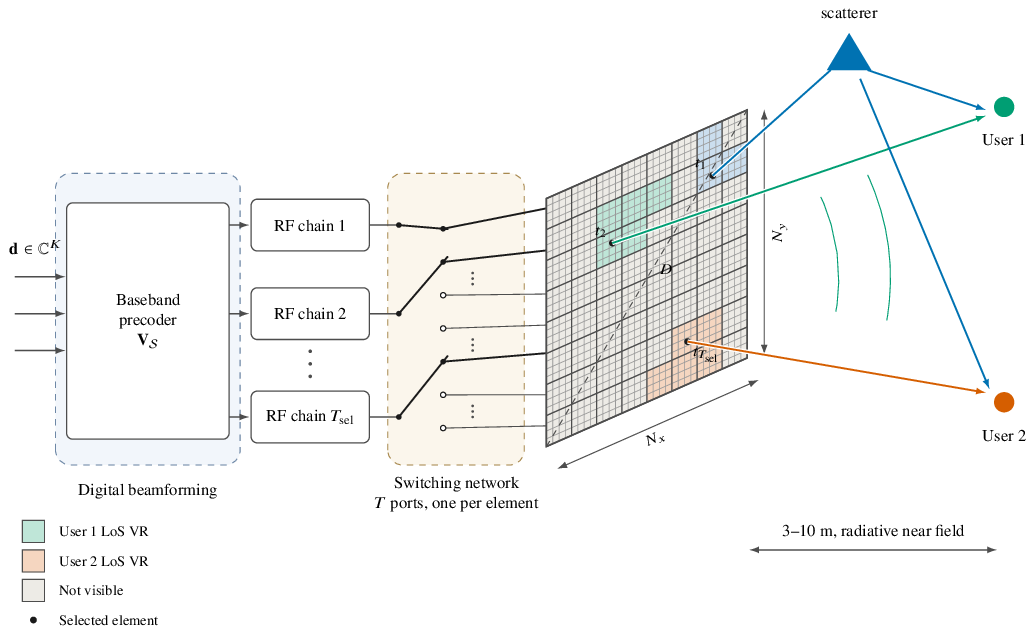}
\caption{System model of the considered multiuser near-field XL-MIMO
downlink with antenna selection and digital beamforming.}
\label{fig:system_model}
\end{figure}

We consider a downlink XL-MIMO system in which a base station (BS)
equipped with an $N_x\times N_y$ UPA serves $K$ single-antenna users,
as illustrated in Fig.~\ref{fig:system_model}. The BS has
$T=N_xN_y$ antenna elements, of which $T_{\rm sel}$ are activated
through an ideal switching network and connected to $T_{\rm sel}$
RF chains, where $K\leq T_{\rm sel}\leq T$. Perfect instantaneous
full-array CSI and the path-wise visibility-region (VR) information
used by VRSO are assumed to be available at the BS. 
Acquiring full-array CSI by sequentially connecting the RF chains
to different antenna groups requires at least
$\lceil T/T_{\rm sel}\rceil$ switching-network configurations,
corresponding to four configurations for $T=1024$ and
$T_{\rm sel}=256$. The associated CSI acquisition overhead, as well
as the insertion loss and power consumption of the switching network,
is not included in the present rate analysis.

The UPA lies in the $xy$-plane and is centered at the origin. For
$m\in\{0,\ldots,N_x-1\}$ and $n\in\{0,\ldots,N_y-1\}$, the position
of antenna element $(m,n)$ is
\begin{equation}
\mathbf s_{m,n}
=
\left[
\left(m-\frac{N_x-1}{2}\right)d,\,
\left(n-\frac{N_y-1}{2}\right)d,\,
0
\right]^T,
\label{eq:antenna_position}
\end{equation}
where $d=\lambda_c/2$, $\lambda_c=c_0/f_c$, $f_c$ is the carrier
frequency, and $c_0$ is the speed of light. The corresponding
one-dimensional antenna index is $t=mN_y+n+1$, and
$\mathbf s_t=\mathbf s_{m,n}$ denotes the position of the $t$th
antenna. User $k$ is located at
\begin{equation}
\mathbf u_k
=
r_k
\left[
\cos\vartheta_k\sin\phi_k,\,
\cos\vartheta_k\cos\phi_k,\,
\sin\vartheta_k
\right]^T,
\label{eq:user_position}
\end{equation}
where $r_k$, $\phi_k$, and $\vartheta_k$ denote its distance, azimuth,
and elevation, respectively, measured with respect to the array center
and plane.

We consider a near-field multipath channel with spatial
nonstationarity across the XL-MIMO aperture, modeled using the
non-uniform spherical-wave (NUSW) channel model in~\cite{Lu2024}. The channel includes a line-of-sight (LoS) component and $L_k$ non-line-of-sight (NLoS) paths. The channel of user $k$ is expressed as
\begin{equation}
\mathbf h_k
=
\alpha_{k,0}\mathbf a(\mathbf u_k)
\odot\mathbf b_k^{\rm LoS}
+
\sum_{\ell=1}^{L_k}
\alpha_{k,\ell}\mathbf a(\mathbf c_{k,\ell})
\odot\mathbf b_{k,\ell}^{\rm NLoS},
\label{eq:user_channel}
\end{equation}
where $L_k$ is the number of NLoS paths,
$\mathbf c_{k,\ell}\in\mathbb R^3$ is the position of the scatterer
associated with the $\ell$th NLoS path, and
$\mathbf a(\cdot)\in\mathbb C^{T}$ denotes the NUSW array response.
For a point $\mathbf p\in\mathbb R^3$, define
$r_{\mathbf p}=\|\mathbf p\|_2$ and
$r_{\mathbf p,t}=\|\mathbf p-\mathbf s_t\|_2$. The $t$th element of
the NUSW response is
\begin{equation}
[\mathbf a(\mathbf p)]_t
=
\frac{r_{\mathbf p}}{r_{\mathbf p,t}}
\exp\!\left[
-j\frac{2\pi}{\lambda_c}
\left(r_{\mathbf p,t}-r_{\mathbf p}\right)
\right],
\quad t=1,\ldots,T.
\label{eq:nusw_response}
\end{equation}
Thus, $\mathbf a(\mathbf p)$ captures the antenna-dependent amplitude
and phase variations of a spherical wave relative to the array center.
The factor $r_{\mathbf p}/r_{\mathbf p,t}$ describes the non-uniform
amplitude across the aperture, while
$r_{\mathbf p,t}-r_{\mathbf p}$ accounts for the corresponding
relative propagation phase.
The LoS path coefficient is
\begin{equation}
\alpha_{k,0}
=
\frac{\sqrt{U}}{r_k}
e^{-j2\pi r_k/\lambda_c},
\label{eq:los_gain}
\end{equation}
where $r_k=\|\mathbf u_k\|_2$ and
$U$ denotes the reference-point antenna gain parameter, which is common to all users.
For isotropic antenna elements, $U=(\lambda_c/4\pi)^2$.
For the $\ell$th NLoS path, the corresponding coefficient is
\begin{equation}
\alpha_{k,\ell}
=
\sqrt{\frac{\beta_k^{\rm NLoS}}{L_k}}\,
g_{k,\ell}
\exp\!\left[
-j\frac{2\pi}{\lambda_c}
\left(r_{k,\ell}^{\rm B}+r_{k,\ell}^{\rm U}\right)
+j\psi_{k,\ell}
\right],
\label{eq:nlos_gain}
\end{equation}
where
$r_{k,\ell}^{\rm B}=\|\mathbf c_{k,\ell}\|_2$ and
$r_{k,\ell}^{\rm U}
=\|\mathbf u_k-\mathbf c_{k,\ell}\|_2$
are the BS--scatterer and scatterer--user distances, respectively.
Following the bistatic radar model in~\cite{Lu2024},
$\beta_k^{\rm NLoS}$ denotes the total NLoS path power between
the user and the array center, given by
$\beta_k^{\rm NLoS}
=\sum_{\ell=1}^{L_k}
\lambda_c^2\sigma_{k,\ell}/
\bigl[(4\pi)^3(r_{k,\ell}^{\rm B})^2
(r_{k,\ell}^{\rm U})^2\bigr]$,
where $\sigma_{k,\ell}$ denotes the scatterer radar cross
section (RCS). The normalized path-amplitude coefficient is
$g_{k,\ell}
=\sqrt{L_k/\beta_k^{\rm NLoS}}\,
\lambda_c\sqrt{\sigma_{k,\ell}}/
\bigl[(4\pi)^{3/2}r_{k,\ell}^{\rm B}r_{k,\ell}^{\rm U}\bigr]$,
which satisfies
$L_k^{-1}\sum_{\ell=1}^{L_k}|g_{k,\ell}|^2=1$.
The scatterer-induced phase $\psi_{k,\ell}$ is drawn uniformly
from $[0,2\pi)$. Paths associated with the same scatterer share
its RCS and phase. The vectors
$\mathbf b_k^{\rm LoS}\in\{0,1\}^{T}$ and
$\mathbf b_{k,\ell}^{\rm NLoS}\in\{0,1\}^{T}$ denote the
antenna-level visibility masks of the LoS and NLoS paths,
respectively. Following~\cite{10715712}, the UPA is partitioned into
subarrays whose visibility states are generated using a
two-dimensional Markov process and subsequently expanded to the
antenna level. The overall multiuser channel is
\begin{equation}
\mathbf H
=
[\mathbf h_1,\ldots,\mathbf h_K]^H
\in\mathbb C^{K\times T}.
\label{eq:full_channel}
\end{equation}

\subsection{Problem Formulation}
\label{sec:problem_formulation}

Let $\mathcal S\subseteq\{1,\ldots,T\}$ denote the common subset of
$T_{\rm sel}$ selected BS antennas, with $|\mathcal S|=T_{\rm sel}$.
The effective channel
$\mathbf H_{\mathcal S}\in\mathbb C^{K\times T_{\rm sel}}$ is obtained
by retaining the columns of $\mathbf H$ indexed by $\mathcal S$, and
$\mathbf h_{k,\mathcal S}\in\mathbb C^{T_{\rm sel}\times1}$ denotes
the corresponding channel of user $k$. Let
$\mathbf V_{\mathcal S}=[\mathbf v_1,\ldots,\mathbf v_K]
\in\mathbb C^{T_{\rm sel}\times K}$ be the digital precoder and
$\mathbf d=[d_1,\ldots,d_K]^T$ the data vector, with
$\mathbb E\{\mathbf d\mathbf d^H\}=\mathbf I_K$. The transmitted signal
is $\mathbf x_{\mathcal S}=\mathbf V_{\mathcal S}\mathbf d$, subject to
$\operatorname{Tr}(\mathbf V_{\mathcal S}\mathbf V_{\mathcal S}^H)
\leq P_{\rm tx}$.
The received signal at user $k$ is
\begin{equation}
y_k
=
\mathbf h_{k,\mathcal S}^{H}\mathbf v_k d_k
+
\sum_{j\neq k}
\mathbf h_{k,\mathcal S}^{H}\mathbf v_j d_j
+
n_k,
\label{eq:received_signal}
\end{equation}
where $n_k\sim\mathcal{CN}(0,\sigma^2)$ denotes the receiver noise. The corresponding SINR is
\begin{equation}
\gamma_k
=
\frac{
|\mathbf h_{k,\mathcal S}^{H}\mathbf v_k|^2
}{
\sum_{j\neq k}
|\mathbf h_{k,\mathcal S}^{H}\mathbf v_j|^2+\sigma^2
}.
\label{eq:sinr}
\end{equation}
Accordingly, the achievable sum rate is
$R_{\rm sum}=\sum_{k=1}^{K}\log_2(1+\gamma_k)$.

The joint antenna-selection and digital-precoding problem is formulated
as
\begin{subequations}
\label{P1}
\begin{align}
\text{(P1)}\quad
\max_{\mathcal S,\mathbf V_{\mathcal S}}
\quad
& \sum_{k=1}^{K}\log_2(1+\gamma_k)
\label{P1a}\\
\text{s.t.}\quad
& \mathcal S\subseteq\{1,\ldots,T\},
\quad |\mathcal S|=T_{\rm sel},
\label{P1b}\\
&
\operatorname{Tr}\!\left(
\mathbf V_{\mathcal S}\mathbf V_{\mathcal S}^{H}
\right)
\leq P_{\rm tx}.
\label{P1c}
\end{align}
\end{subequations}
Problem~(P1) is mixed discrete--continuous since the selected antenna
subset determines the effective channel over which the digital
precoder is optimized.

\section{Visibility-Region-Guided Sparse Optimization}
\label{sec:vrso}

Problem~(P1) jointly determines the selected antennas and the
multiuser digital precoder and is difficult to solve directly because
of the discrete antenna-selection constraint. To avoid an exhaustive search over
antenna subsets, we embed the AS decision into the rows of the digital
precoder. Let
$\mathbf V=[\mathbf v_1,\ldots,\mathbf v_K]\in\mathbb C^{T\times K}$.
Since the $t$th row $\mathbf V_{t,:}$ contains the precoding
coefficients associated with antenna $t$, a zero row indicates that
the corresponding antenna is inactive. Hence, (P1) can be rewritten
as
\begin{subequations}
\label{P2}
\begin{align}
\text{(P2)}\quad
\max_{\mathbf V}\quad
& R_{\rm sum}(\mathbf V)
\\
\text{s.t.}\quad
& \operatorname{Tr}(\mathbf V\mathbf V^H)\leq P_{\rm tx},
\\
& \|\mathbf V\|_{2,0}\leq T_{\rm sel}.
\end{align}
\end{subequations}
We replace the row-sparsity constraint by the following smoothed group-sparsity
penalty
\begin{equation}
\Omega(\mathbf V)
=
\sum_{t=1}^{T}
\sqrt{\|\mathbf V_{t,:}\|_2^2+\epsilon_{\rm sp}},
\label{eq:sparse_penalty}
\end{equation}
and consider
\begin{equation}
\begin{aligned}
\text{(P3)}\quad
\max_{\mathbf V}\quad
&
R_{\rm sum}(\mathbf V)
-\lambda_{\rm sp}\Omega(\mathbf V)
\\
\text{s.t.}\quad
&
\operatorname{Tr}(\mathbf V\mathbf V^H)\leq P_{\rm tx},
\end{aligned}
\label{P3}
\end{equation}
where $\lambda_{\rm sp}>0$ is the sparsity penalty weight and
$\epsilon_{\rm sp}>0$ is a smoothing parameter. The penalty
suppresses weak precoder rows, while the required number of selected
antennas is enforced through progressive antenna pruning.

Before solving \eqref{P3}, we exploit the path-wise VR information in
\eqref{eq:user_channel} to reduce the antenna search space. Let
$\mathbf h_k^{(0)}=\alpha_{k,0}\mathbf a(\mathbf u_k)\odot\mathbf b_k^{\rm LoS}$
and
$\mathbf h_k^{(\ell)}=\alpha_{k,\ell}\mathbf a(\mathbf c_{k,\ell})\odot\mathbf b_{k,\ell}^{\rm NLoS}$,
$\ell=1,\ldots,L_k$, denote the path components in
\eqref{eq:user_channel}, and let $b_{k,\ell,t}$ denote the $t$th entry of
the corresponding visibility mask, with $\ell=0$ indicating the LoS
path. The normalized power of path $\ell$ is
$\bar P_{k,\ell}
=
\|\mathbf h_k^{(\ell)}\|_2^2/
\sum_{\ell'=0}^{L_k}\|\mathbf h_k^{(\ell')}\|_2^2$,
and its aggregate contribution to antenna $t$ is given by
$\Psi_{k,t}
=
\sum_{\ell=0}^{L_k}
\bar P_{k,\ell}b_{k,\ell,t}$.
The antenna score is obtained by normalizing each user's contribution
and aggregating across users as
\begin{equation}
\eta_t
=
\sum_{k=1}^{K}
\frac{\Psi_{k,t}}
{\sum_{t'=1}^{T}\Psi_{k,t'}}.
\label{eq:vr_ant_score}
\end{equation}
This normalization prevents users with larger VRs from dominating the
ranking. Each generated user has at least one visible path, so the
normalization denominator is strictly positive. The candidate antenna set is then
\begin{equation}
\mathcal C
=
\operatorname{Top}_{T_{\rm c}}
(\eta_1,\ldots,\eta_T),
\label{eq:vr_candidate_set}
\end{equation}
where $T_{\rm sel}\leq T_{\rm c}\leq T$. The sparse optimization is
performed over $\mathbf H_{:,\mathcal C}$, while $T_{\rm c}=T$
corresponds to the case without VR-based candidate reduction.

To solve \eqref{P3} over the candidate antennas, we adopt the WMMSE
approach~\cite{Shi2011WMMSE}. Let $\varphi_k$ and $w_k>0$ denote the
receive filter and WMMSE weight of user $k$, respectively, and define
$\boldsymbol{\varphi}=[\varphi_1,\ldots,\varphi_K]^T$ and
$\mathbf w=[w_1,\ldots,w_K]^T$. For
notational simplicity, $\mathbf H$ and $\mathbf h_k$ below denote the
channel associated with the current antenna set. With the estimate
$\hat d_k=\varphi_k^*y_k$, the mean-square error (MSE) is
$e_k=\mathbb E\{|\hat d_k-d_k|^2\}$, which expands as
\begin{equation}
e_k
=
|\varphi_k|^2
\left(
\sum_{j=1}^{K}
|\mathbf h_k^H\mathbf v_j|^2+\sigma^2
\right)
-
2\Re\!\left\{
\varphi_k^*\mathbf h_k^H\mathbf v_k
\right\}
+1.
\label{eq:wmmse_mse}
\end{equation}
After converting the base-2 rate to the natural-log WMMSE objective,
the corresponding sparsity coefficient is
$\lambda_{\rm W}=\lambda_{\rm sp}\ln 2$. Problem~\eqref{P3} can then
be equivalently addressed through
\begin{equation}
\begin{aligned}
\min_{\mathbf V,\boldsymbol{\varphi},\mathbf w}\quad
&
\sum_{k=1}^{K}
\left(
w_ke_k-\log w_k
\right)
+
\lambda_{\rm W}\Omega(\mathbf V)
\\
\text{s.t.}\quad
&
\operatorname{Tr}(\mathbf V\mathbf V^H)\leq P_{\rm tx}.
\end{aligned}
\label{eq:sparse_wmmse_problem}
\end{equation}
For fixed $\mathbf V$, the minimum mean-square error (MMSE) receive filter is
\begin{equation}
\varphi_k
=
\frac{\mathbf h_k^H\mathbf v_k}
{\sum_{j=1}^{K}
|\mathbf h_k^H\mathbf v_j|^2+\sigma^2}.
\label{eq:wmmse_receiver_update}
\end{equation}
The resulting minimum MSE and the corresponding WMMSE weight are
\begin{equation}
e_k^{\rm MMSE}
=
(1+\gamma_k)^{-1},
\label{eq:wmmse_mmse}
\end{equation}
\begin{equation}
w_k
=
\left(e_k^{\rm MMSE}\right)^{-1}.
\label{eq:wmmse_weight_update}
\end{equation}
Using the current receive filters and WMMSE weights, define
\begin{equation}
\boldsymbol\Lambda
=
\operatorname{diag}
\left(
|\varphi_1|^2w_1,\ldots,
|\varphi_K|^2w_K
\right)
\in\mathbb R_{+}^{K\times K},
\label{eq:wmmse_lambda}
\end{equation}
and
\begin{equation}
\boldsymbol\Upsilon
=
\operatorname{diag}
\left(
\varphi_1w_1,\ldots,
\varphi_Kw_K
\right)
\in\mathbb C^{K\times K}.
\label{eq:wmmse_upsilon}
\end{equation}
Here, $\boldsymbol\Lambda$ collects the coefficients of the quadratic
received-power terms in the weighted MSE objective, whereas
$\boldsymbol\Upsilon$ collects the coefficients of the desired-signal
terms.

The remaining difficulty is the nonlinear sparsity term in the
precoder update. We handle it using MM. Let
$p_t=\|\mathbf V_{t,:}\|_2^2$. Since
$\sqrt{p_t+\epsilon_{\rm sp}}$ is concave in $p_t$, its first-order
Taylor expansion at
$p_t^{(r-1)}
=\|\mathbf V_{t,:}^{(r-1)}\|_2^2$
gives
\begin{equation}
\sqrt{p_t+\epsilon_{\rm sp}}
\leq
\sqrt{p_t^{(r-1)}+\epsilon_{\rm sp}}
+
\frac{
p_t-p_t^{(r-1)}
}{
2\sqrt{p_t^{(r-1)}+\epsilon_{\rm sp}}
}.
\label{eq:mm_taylor}
\end{equation}
The bound is tight at the current iterate. After removing terms
independent of $\mathbf V$, the MM weight of antenna $t$ is
\begin{equation}
q_t^{(r)}
=
\frac{1}
{2\sqrt{
\|\mathbf V_{t,:}^{(r-1)}\|_2^2+\epsilon_{\rm sp}
}}.
\label{eq:mm_weight_scalar}
\end{equation}
The associated MM diagonal matrix is
\begin{equation}
\mathbf D^{(r)}
=
\operatorname{diag}
\left(
q_1^{(r)},\ldots,q_N^{(r)}
\right),
\label{eq:mm_weight_update}
\end{equation}
where $N$ denotes the number of antennas retained in the current
pruning stage. Within a stage, the penalty in \eqref{eq:sparse_penalty}
is evaluated only over these $N$ retained rows. Hence, up to an
additive constant, it is majorized by
$\operatorname{Tr}(\mathbf V^H\mathbf D^{(r)}\mathbf V)$.
For fixed $\mathbf D^{(r)}$, $\{\varphi_k\}$, and $\{w_k\}$, the
precoder subproblem becomes
\begin{equation}
\begin{aligned}
\min_{\mathbf V}\quad
&
\operatorname{Tr}
\left(
\mathbf V^H\mathbf H^H
\boldsymbol\Lambda\mathbf H\mathbf V
\right)
-
2\Re\!\left\{
\operatorname{Tr}
\left(
\mathbf V^H\mathbf H^H\boldsymbol\Upsilon
\right)
\right\}
\\
&+
\lambda_{\rm W}
\operatorname{Tr}
\left(
\mathbf V^H\mathbf D^{(r)}\mathbf V
\right)
\\
\text{s.t.}\quad
&
\operatorname{Tr}(\mathbf V\mathbf V^H)
\leq P_{\rm tx}.
\end{aligned}
\label{eq:sparse_wmmse_precoder_problem}
\end{equation}
Introducing $\mu\geq0$ for the transmit-power constraint gives the
stationarity condition
\begin{equation}
\left(
\mathbf H^H\boldsymbol\Lambda\mathbf H
+
\lambda_{\rm W}\mathbf D^{(r)}
+
\mu\mathbf I_N
\right)
\mathbf V
=
\mathbf H^H\boldsymbol\Upsilon.
\label{eq:sparse_wmmse_stationarity}
\end{equation}
Thus, the proposed sparse precoder update is
\begin{equation}
\mathbf V^{(r)}(\mu)
=
\left(
\mathbf H^H\boldsymbol\Lambda\mathbf H
+
\lambda_{\rm W}\mathbf D^{(r)}
+
\mu\mathbf I_N
\right)^{-1}
\mathbf H^H\boldsymbol\Upsilon.
\label{eq:sparse_precoder_update}
\end{equation}
The additional term
$\lambda_{\rm W}\mathbf D^{(r)}$ provides antenna-dependent
regularization within the WMMSE update, thereby coupling antenna selection and
digital beamforming. The multiplier $\mu$ is obtained by bisection when the transmit-power constraint is active.

The sparse MM--WMMSE iterations are combined with progressive antenna
pruning. Let $\{N_s\}_{s=0}^{S}$ denote a prescribed pruning schedule,
where $N_0=T_{\rm c}$, $N_S=T_{\rm sel}$, and
$N_0>N_1>\cdots>N_S$. Let $\mathcal A_s$ denote the active antenna
set at stage $s$. At iteration $r$, the relative
objective variation is
$\delta^{(r)}
=
|\mathcal J_{\rm p}^{(r)}-\mathcal J_{\rm p}^{(r-1)}|/
|\mathcal J_{\rm p}^{(r-1)}|$, where $\mathcal J_{\rm p}^{(r)}$ is the objective
value of \eqref{eq:sparse_wmmse_problem}. For $s<S$, the next-stage antenna set
$\mathcal A_{s+1}^{(r)}$ is obtained by retaining the $N_{s+1}$
antennas in $\mathcal A_s$ associated with the largest row powers
$\|\mathbf V_{t,:}^{(r)}\|_2^2$. A stage is regarded as converged when
$\delta^{(r)}\leq\epsilon_{\rm conv}$ and the next-stage antenna set
remains unchanged for $N_{\rm stab}$ consecutive iterations. Here,
$\epsilon_{\rm conv}$ is the objective convergence tolerance and
$N_{\rm stab}$ is the required number of consecutive stable antenna
decisions. If this criterion is not met, the stage terminates at the
configured iteration limit. At stage termination, the retained antennas
define $\mathcal A_{s+1}$, the precoder is restricted to these antennas
and rescaled to the transmit-power budget, and the procedure continues
until $N_S=T_{\rm sel}$. Sparse-MM optimization is also performed
on this final support, using the same objective tolerance and iteration
limit, with antenna-set stability automatic because the support is fixed.

Once the final selected antenna set $\mathcal S$ is obtained, the
sparsity penalty is removed and conventional WMMSE is applied over
$\mathbf H_{\mathcal S}$ to refine the digital precoder. The receive
filter is
\begin{equation}
\varphi_k
=
\frac{
\mathbf h_{k,\mathcal S}^H
\mathbf v_k
}{
\sum_{j=1}^{K}
\left|
\mathbf h_{k,\mathcal S}^H
\mathbf v_j
\right|^2+\sigma^2
}.
\label{eq:final_wmmse_receiver}
\end{equation}
The corresponding minimum MSE and WMMSE weight are given by
\eqref{eq:wmmse_mmse} and \eqref{eq:wmmse_weight_update}, respectively.
Using \eqref{eq:wmmse_lambda} and \eqref{eq:wmmse_upsilon} with the
current selected-channel WMMSE variables, the digital precoder is
updated as
\begin{equation}
\mathbf V_{\mathcal S}(\mu)
=
\left(
\mathbf H_{\mathcal S}^H
\boldsymbol\Lambda
\mathbf H_{\mathcal S}
+
\mu\mathbf I_{T_{\rm sel}}
\right)^{-1}
\mathbf H_{\mathcal S}^H
\boldsymbol\Upsilon.
\label{eq:final_wmmse_precoder}
\end{equation}
The receiver, weight, and precoder updates are repeated until the
relative change in the achievable sum rate falls below the prescribed
tolerance or the maximum number of iterations is reached.

The convergence of VRSO is established stage by stage. Within a
pruning stage, the antenna set is fixed and the sparsity term is
majorized at every MM iteration by the tight quadratic surrogate in
\eqref{eq:mm_weight_scalar}--\eqref{eq:mm_weight_update}. The receive
filter, weight, and precoder updates each minimize this surrogate with
respect to one block of variables, and the surrogate coincides with
\eqref{eq:sparse_wmmse_problem} at the current iterate. Hence,
$\mathcal J_{\rm p}^{(r)}$ is nonincreasing within the stage. Since
$\mathcal J_{\rm p}^{(r)}$ is also bounded below under the
transmit-power constraint, it converges within each stage. Monotonicity
is not guaranteed across stages, because pruning removes precoder rows
and the smoothing parameter depends on the number of retained antennas. Therefore, the objective can increase at a stage boundary. However, each
stage terminates either when its stopping rule is met or at the
iteration limit, there are $S$ pruning stages followed by sparse-MM optimization on the final support, and the final
WMMSE refinement is a block-coordinate descent procedure that converges
to a stationary point for the fixed set
$\mathcal S$~\cite{Shi2011WMMSE}. VRSO therefore terminates after a
finite number of iterations.
Algorithm~\ref{alg:vrso_wmmse} summarizes the complete procedure.

\begin{algorithm}[t!]
\caption{VRSO for Joint Antenna Selection and Beamforming}
\label{alg:vrso_wmmse}
\KwIn{$\mathbf H$, VR information, $T_{\rm sel}$, $T_{\rm c}$,
$\{N_s\}_{s=0}^{S}$, $P_{\rm tx}$, $\sigma^2$, $N_{\rm init}$}
\KwOut{$\mathcal S$, $\mathbf V_{\mathcal S}$}

Compute $\{\eta_t\}$ using \eqref{eq:vr_ant_score} and obtain
$\mathcal C$ using \eqref{eq:vr_candidate_set}\;

Set $\mathcal A_0=\mathcal C$ and initialize $\mathbf V^{(0)}$ by \eqref{eq:rzf_definition} over
$\mathbf H_{:,\mathcal A_0}$\;

Use the prescribed pruning schedule
$N_0>N_1>\cdots>N_S$\;

\For{$s=0,\ldots,S$}{

    Set $\mathbf H_s=\mathbf H_{:,\mathcal A_s}$\;

    \Repeat{\upshape the stage stopping rule is met}{

        Update $\mathbf D^{(r)}$ using
        \eqref{eq:mm_weight_scalar}--\eqref{eq:mm_weight_update}\;

        Update $\{\varphi_k\}$ and $\{w_k\}$ using
        \eqref{eq:wmmse_receiver_update}--\eqref{eq:wmmse_weight_update}\;

        Update $\mathbf V^{(r)}$ using
        \eqref{eq:sparse_precoder_update}\;

        Evaluate $\delta^{(r)}$\;
        \If{$s<S$}{
            Compute $\mathcal A_{s+1}^{(r)}$ and check antenna-set stability\;
        }
    }

    \If{$s<S$}{
        Set $\mathcal A_{s+1}=\mathcal A_{s+1}^{(r)}$\;
        Restrict and rescale $\mathbf V$ over $\mathcal A_{s+1}$\;
    }
}

Set $\mathcal S=\mathcal A_S$ and
$\mathbf H_{\mathcal S}=\mathbf H_{:,\mathcal S}$\;

\For{$i=1,\ldots,N_{\rm init}$}{
    Draw an independent complex Gaussian precoder and normalize
    it to $P_{\rm tx}$\;
    \Repeat{\upshape the WMMSE stopping rule is met}{
        Update $\{\varphi_k\}$ and $\{w_k\}$ using
        \eqref{eq:final_wmmse_receiver}, \eqref{eq:wmmse_mmse}, and
        \eqref{eq:wmmse_weight_update}\;
        Update $\mathbf V_{\mathcal S}$ using
        \eqref{eq:final_wmmse_precoder}, with $\mu$ obtained by
        bisection when required\;
    }
    Record the final precoder and its sum rate\;
}
Retain the final precoder with the highest sum rate\;

\Return{$\mathcal S,\mathbf V_{\mathcal S}$}\;
\end{algorithm}

\section{GNN-Based Joint Antenna-Selection and Beamforming Framework}
\label{sec:deep_learning}

\begin{figure}[!t]
\centering
\includegraphics[width=\columnwidth]{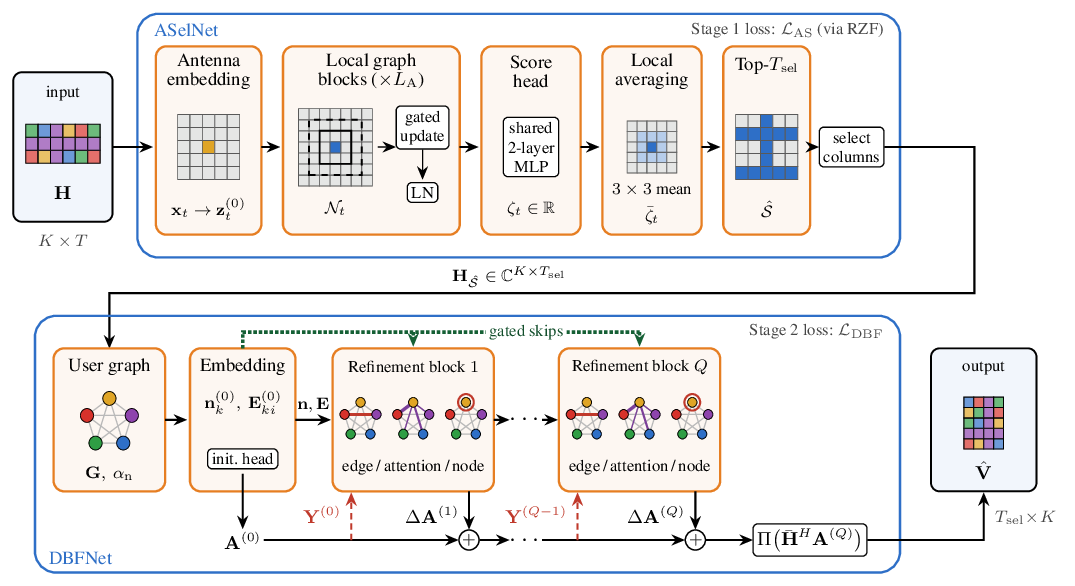}
\caption{Architecture of the proposed GNN-based joint antenna-selection and beamforming framework. ASelNet
is trained in Stage~1 with $\mathcal L_{\rm AS}$ evaluated through RZF, and DBFNet is trained
in Stage~2 with $\mathcal L_{\rm DBF}$.}
\label{fig:joint_model}
\end{figure}

Although VRSO provides an optimization-based solution to the joint
antenna-selection and beamforming problem, its online execution requires iterative sparse-MM and
WMMSE updates for each channel realization. This motivates a learned
mapping from the instantaneous CSI directly to the antenna-selection
and beamforming decisions. A GNN is well suited to this task because both parts of the problem possess an inherent
relational structure. Accordingly,
we employ a local antenna graph for antenna selection and a complete
user graph for digital beamforming.
The proposed framework consists of ASelNet and DBFNet, parameterized by
trainable weights $\boldsymbol{\theta}_{\rm A}$ and
$\boldsymbol{\theta}_{\rm B}$, respectively. In compact form, the two mappings are
$\hat{\mathcal S}=
\operatorname{Top}_{T_{\rm sel}}
(\Phi_{\boldsymbol{\theta}_{\rm A}}^{\rm AS}(\mathbf H))$
and
$\hat{\mathbf V}=
\Phi_{\boldsymbol{\theta}_{\rm B}}^{\rm DBF}
(\mathbf H_{\hat{\mathcal S}},P_{\rm tx},\sigma^2)$. The complete
architecture is illustrated in
Fig.~\ref{fig:joint_model}.

\subsection{Antenna Selection Network}

The goal of ASelNet is to predict the activated antenna subset from the
instantaneous full-array channel $\mathbf H\in\mathbb C^{K\times T}$.
To this end, ASelNet generates one selection score for each of the $T$
transmit antennas, and the $T_{\rm sel}$ antennas with the largest
scores are activated. To exploit the physical structure of the UPA, we
represent the array as a local antenna graph, where each node
corresponds to an antenna element and the neighborhood of each node is
determined by the spatial locations of the elements. Using the UPA
indexing $(m,n)$ introduced in Section~\ref{sec:systemmodel}, we
identify antenna $t\in\{1,\ldots,T\}$ with its coordinates through
$t=t(m,n)=mN_y+n+1$ and write $h_{k,m,n}\equiv h_{k,t(m,n)}$
whenever the coordinate form is more convenient. For further use, we
define the local neighborhood of antenna $t=t(m,n)$ with radius $r$ as
\begin{equation}
\mathcal N_t(r)
=\bigl\{t(m',n') : \max\{|m'-m|,|n'-n|\}\le r\bigr\},
\label{eq:asel_neighborhood}
\end{equation}
where only valid array positions are included.

ASelNet first transforms each channel column
$\mathbf H_{:,t}\in\mathbb C^K$ into a real-valued descriptor
$\mathbf x_t=[x_{t,1},\ldots,x_{t,13}]^T\in\mathbb R^{13}$, which
summarizes the channel strength, the phase characteristics, and the
local spatial variation at antenna $t$. Let $h_{k,t}=[\mathbf H]_{k,t}$
denote the channel coefficient between antenna $t$ and user $k$, and
define $a_{k,t}=|h_{k,t}|$, $p_{k,t}=|h_{k,t}|^2$, and
$\theta_{k,t}=\arg(h_{k,t})$. Specifically, the seven strength-related
entries are the total power $x_{t,1}=\sum_{k=1}^{K}p_{k,t}$, the
average power $x_{t,2}=K^{-1}\sum_{k=1}^{K}p_{k,t}$, the normalized
user-wise power contribution
$x_{t,3}=\sum_{k=1}^{K}p_{k,t}/(\sum_{q=1}^{T}p_{k,q}+\epsilon)$, the
maximum power $x_{t,4}=\max_k p_{k,t}$, the magnitude standard deviation
$x_{t,5}=[K^{-1}\sum_{k=1}^{K}(a_{k,t}-\bar a_t)^2]^{1/2}$, the average
magnitude $x_{t,6}=\bar a_t$, and the maximum magnitude
$x_{t,7}=\max_k a_{k,t}$, where $\bar a_t=K^{-1}\sum_{k=1}^{K}a_{k,t}$
and $\epsilon>0$ ensures numerical stability. The four phase-sensitive
entries are given as $x_{t,8}=K^{-1}\sum_{k=1}^{K}\Re\{h_{k,t}\}$,
$x_{t,9}=K^{-1}\sum_{k=1}^{K}\Im\{h_{k,t}\}$,
$x_{t,10}=K^{-1}\sum_{k=1}^{K}\cos\theta_{k,t}$, and
$x_{t,11}=K^{-1}\sum_{k=1}^{K}\sin\theta_{k,t}$, where the cosine and
sine of the phase are used instead of the phase itself to avoid the
discontinuity at $-\pi$ and $\pi$. To capture the local spatial
variation of the channel, we further define the backward magnitude
differences $\Delta_xa_{k,m,n}=a_{k,m,n}-a_{k,m-1,n}$ and
$\Delta_ya_{k,m,n}=a_{k,m,n}-a_{k,m,n-1}$, as well as the corresponding
wrapped-phase differences
$\Delta_x^\circ\theta_{k,m,n}=\operatorname{wrap}(\theta_{k,m,n}-\theta_{k,m-1,n})$
and
$\Delta_y^\circ\theta_{k,m,n}=\operatorname{wrap}(\theta_{k,m,n}-\theta_{k,m,n-1})$,
where $\operatorname{wrap}(\delta)=\operatorname{atan2}(\sin\delta,\cos\delta)$,
and the differences that are unavailable at the UPA boundaries are set
to zero. Then, the remaining two entries are given as
$x_{t,12}=(2K)^{-1}\sum_{k=1}^{K}(|\Delta_xa_{k,m,n}|+|\Delta_ya_{k,m,n}|)$
and
$x_{t,13}=(2K)^{-1}\sum_{k=1}^{K}(|\Delta_x^\circ\theta_{k,m,n}|+|\Delta_y^\circ\theta_{k,m,n}|)$,
which describe the local magnitude and phase variations around antenna
$t=t(m,n)$, respectively. Finally, each descriptor component is standardized across the antenna
dimension of the current channel realization. Specifically, for
$i\in\{1,\ldots,13\}$, we use
$\tilde{x}_{t,i}=(x_{t,i}-\bar{x}_i)/s_i$, where $\bar{x}_i$ and
$s_i$ denote the mean and standard deviation of feature $i$ over the
$T$ antennas. The resulting standardized descriptor is denoted by
$\tilde{\mathbf x}_t\in\mathbb R^{13}$.

Let $d_{\rm A}$ denote the antenna-embedding dimension. A shared linear
projection maps each standardized descriptor to an initial embedding
$\mathbf z_t^{(0)}=\mathbf W_0\tilde{\mathbf x}_t+\mathbf c_0
\in\mathbb R^{d_{\rm A}}$, where
$\mathbf W_0\in\mathbb R^{d_{\rm A}\times13}$ and
$\mathbf c_0\in\mathbb R^{d_{\rm A}}$ are trainable parameters. The
embeddings are then refined by $L_{\rm A}$ local graph blocks, in which
each antenna exchanges information with the antennas in its
neighborhood $\mathcal N_t(r_{\rm A})$, where $r_{\rm A}$ is the
prescribed neighborhood radius. Specifically, at the $a$th graph
block with $a\in\{0,\ldots,L_{\rm A}-1\}$, antenna $t$ first
aggregates the embeddings of its neighbors as
\begin{equation}
\bar{\mathbf z}_t^{(a)}
=\frac{1}{|\mathcal N_t(r_{\rm A})|}
\sum_{t'\in\mathcal N_t(r_{\rm A})}\mathbf z_{t'}^{(a)}.
\end{equation}
Then, a candidate representation and a learnable gate are respectively
computed as
\begin{align}
\mathbf o_t^{(a)}
&=\mathbf W_s^{(a)}\mathbf z_t^{(a)}
+\mathbf W_n^{(a)}\bar{\mathbf z}_t^{(a)}
+\mathbf c_{\rm o}^{(a)},\\
\boldsymbol{\chi}_t^{(a)}
&=\operatorname{sigm}\bigl(
\mathbf W_g^{(a)}[\mathbf z_t^{(a)};\bar{\mathbf z}_t^{(a)}]
+\mathbf c_g^{(a)}\bigr),
\end{align}
where $\mathbf W_s^{(a)},\mathbf W_n^{(a)}
\in\mathbb R^{d_{\rm A}\times d_{\rm A}}$,
$\mathbf W_g^{(a)}\in\mathbb R^{d_{\rm A}\times2d_{\rm A}}$, and
$\mathbf c_{\rm o}^{(a)},\mathbf c_g^{(a)}\in\mathbb R^{d_{\rm A}}$
are trainable parameters, so that
$\boldsymbol{\chi}_t^{(a)}\in(0,1)^{d_{\rm A}}$. The gate adaptively
controls how much new neighborhood information is admitted into the
embedding of antenna $t$, which is updated as
\begin{equation}
\mathbf z_t^{(a+1)}
=\operatorname{LN}\!\Bigl(
\boldsymbol{\chi}_t^{(a)}\odot\operatorname{GELU}(\mathbf o_t^{(a)})
+(\mathbf 1-\boldsymbol{\chi}_t^{(a)})\odot\mathbf z_t^{(a)}
\Bigr).
\label{eq:asel_graph_block}
\end{equation}
After the final graph block, a shared two-layer prediction head maps
each embedding $\mathbf z_t^{(L_{\rm A})}$ to a scalar antenna score,
which is given as
\begin{equation}
\zeta_t=\mathbf w_2^T\operatorname{GELU}\bigl(
\mathbf W_1\mathbf z_t^{(L_{\rm A})}+\mathbf c_1\bigr)+c_2,
\end{equation}
where $\mathbf W_1\in\mathbb R^{d_{\rm A}\times d_{\rm A}}$,
$\mathbf c_1,\mathbf w_2\in\mathbb R^{d_{\rm A}}$, and $c_2\in\mathbb R$
are trainable parameters. To promote spatially consistent antenna
decisions, each score is further averaged over the $3\times3$
neighborhood of its antenna, i.e.,
\begin{equation}
\bar\zeta_t=\frac{1}{|\mathcal N_t(1)|}
\sum_{t'\in\mathcal N_t(1)}\zeta_{t'},
\end{equation}
and the resulting score vector is denoted by
$\bar{\boldsymbol\zeta}=[\bar\zeta_1,\ldots,\bar\zeta_T]^T\in\mathbb R^T$.
During validation and testing, the constraint on the number of
selected antennas is imposed exactly by
\begin{equation}
\hat{\mathcal S}
=\operatorname{Top}_{T_{\rm sel}}(\bar{\boldsymbol{\zeta}}),
\label{eq:asel_inference}
\end{equation}
so that $\hat{\mathcal S}\subseteq\{1,\ldots,T\}$ and
$|\hat{\mathcal S}|=T_{\rm sel}$. The selected channel
$\mathbf H_{\hat{\mathcal S}}\in\mathbb C^{K\times T_{\rm sel}}$ is then
formed by retaining the columns of $\mathbf H$ indexed by
$\hat{\mathcal S}$ and is passed to DBFNet.

During training, we employ Gumbel-Top-$k$ sampling~\cite{Kool2019GumbelTopK}
to generate the hard antenna decision and use a straight-through gradient
estimator~\cite{Bengio2013ST} to maintain a differentiable gradient path. Specifically, each smoothed score is perturbed as $\kappa_t=\bar{\zeta}_t+\nu_t$, where $\nu_t=-\log(-\log u_t)$ and $u_t\sim\mathcal U(0,1)$, and the perturbed scores are collected in $\boldsymbol{\kappa}=[\kappa_1,\ldots,\kappa_T]^T$. The hard mask $m_{{\rm hard},t}=\mathbbm{1}\{t\in\operatorname{Top}_{T_{\rm sel}}(\boldsymbol{\kappa})\}$ selects exactly $T_{\rm sel}$ antennas in the forward pass. To provide the gradient path, we construct the differentiable soft mask $m_{{\rm soft},t}=\operatorname{clip}_{[0,1]}(T_{\rm sel}\rho_t/\sum_{q=1}^{T}\rho_q)$, where $\rho_t=\operatorname{sigm}(\kappa_t/\tau)$ and $\tau>0$ denotes the temperature. Let $\mathbf m_{\rm hard}=[m_{{\rm hard},1},\ldots,m_{{\rm hard},T}]^T$ and $\mathbf m_{\rm soft}=[m_{{\rm soft},1},\ldots,m_{{\rm soft},T}]^T$. The two masks are combined through the straight-through construction
\begin{equation}
\tilde{\mathbf m}
=
\mathbf m_{\rm hard}
+
\mathbf m_{\rm soft}
-
\operatorname{sg}(\mathbf m_{\rm soft}).
\label{eq:straight_through}
\end{equation}
By construction, $\tilde{\mathbf m}$ equals $\mathbf m_{\rm hard}$ in the forward pass and therefore satisfies $\sum_{t=1}^{T}\tilde m_t=T_{\rm sel}$, while its gradients are propagated through $\mathbf m_{\rm soft}$.

\subsection{Digital Beamforming Network}
\label{subsec:dbfnet}

After antenna selection, DBFNet, shown in the lower part of
Fig.~\ref{fig:joint_model}, operates on the selected channel
$\mathbf H_{\hat{\mathcal S}}\in\mathbb C^{K\times T_{\rm sel}}$. To
reduce variations in the absolute channel scale, the selected channel
is normalized as $\bar{\mathbf H}=\mathbf H_{\hat{\mathcal S}}/\xi$,
where $\xi=\sqrt{\|\mathbf H_{\hat{\mathcal S}}\|_F^2/(KT_{\rm sel})}$.
The normalized Gram matrix is
$\mathbf G=\bar{\mathbf H}\bar{\mathbf H}^{H}/T_{\rm sel}
\in\mathbb C^{K\times K}$, whose diagonal and off-diagonal entries
describe the individual user-channel strengths and the inter-user
coupling, respectively, and
$\alpha_{\rm n}=K\sigma^2/(P_{\rm tx}\xi^2T_{\rm sel})$ denotes the
corresponding normalized noise level. Rather than directly
predicting a $T_{\rm sel}\times K$ complex precoder, DBFNet exploits
the fact that the relevant beamforming directions can be restricted to
the subspace spanned by the selected user channels~\cite{6832894}.
Accordingly, DBFNet predicts a user-domain coefficient matrix
$\mathbf A\in\mathbb C^{K\times K}$ and constructs
\begin{equation}
\hat{\mathbf V}
=\Pi(\bar{\mathbf H}^{H}\mathbf A)
=\sqrt{P_{\rm tx}}\,
\frac{\bar{\mathbf H}^{H}\mathbf A}
{\|\bar{\mathbf H}^{H}\mathbf A\|_F},
\label{eq:dbf_precoder}
\end{equation}
where $\Pi(\cdot)$ denotes transmit-power normalization.

DBFNet operates over a complete directed user graph whose $K$ nodes
represent the served users and whose edges represent all ordered user
pairs $(k,i)$, including the self-pairs. For user $k$, let
$b_{k,t}=|[\bar{\mathbf H}]_{k,t}|$, and let $\bar b_k$, $s_{b,k}$, and
$\breve b_k$ denote the mean, standard deviation, and root mean square
of $\{b_{k,t}\}_t$ over the $T_{\rm sel}$ selected antennas. Similarly,
$\bar h_k^{\rm R}$ and $\bar h_k^{\rm I}$ denote the averages of
$\Re\{[\bar{\mathbf H}]_{k,t}\}$ and $\Im\{[\bar{\mathbf H}]_{k,t}\}$
over $t$. Moreover, define $\bar G=K^{-1}\sum_{j=1}^{K}G_{jj}$,
$\tilde G_{ki}=G_{ki}/\bar G$,
$\varrho_{ki}=|G_{ki}|/\sqrt{G_{kk}G_{ii}}$,
$\bar\varrho_k=(K-1)^{-1}\sum_{i\neq k}\varrho_{ki}$, and
$\tilde\alpha=\tanh(\log_{10}\alpha_{\rm n}/10)$. The 12-dimensional
node descriptor and the 9-dimensional edge descriptor are then given as
\begin{align}
\mathbf f_k=\big[
&\bar b_k,\,s_{b,k},\,\max\nolimits_t b_{k,t},\,\breve b_k,\,
\bar h_k^{\rm R},\,\bar h_k^{\rm I},
\nonumber\\
&\log(1+G_{kk}),\,\bar\varrho_k,\,\max\nolimits_{i\neq k}\varrho_{ki},
\nonumber\\
&\log\bigl(1+\textstyle\sum_{i}|G_{ki}|\bigr),\,
\tilde G_{kk},\,\tilde\alpha\big]^T,
\label{eq:dbf_node_descriptor}\\
\mathbf e_{ki}=\big[
&\Re\{\tilde G_{ki}\},\,\Im\{\tilde G_{ki}\},\,|\tilde G_{ki}|,\,
\varrho_{ki},\,\log(1+|\tilde G_{ki}|),
\nonumber\\
&|G_{ki}|/\textstyle\sum_{j}|G_{kj}|,\,
|G_{ki}|/\textstyle\sum_{j}|G_{ji}|,
\nonumber\\
&\mathbbm{1}\{k=i\},\,\tilde\alpha\big]^T.
\label{eq:dbf_edge_descriptor}
\end{align}
The node descriptor summarizes the magnitude distribution and complex
components of the normalized channel of user $k$, its strength and
coupling with the other users, and the normalized noise level. For
$K=1$, the off-diagonal correlation features are set to zero. The edge
descriptor contains the normalized complex coupling, its magnitude and
correlation, its relative contribution within the corresponding
Gram-matrix row and column, the self-edge indicator, and the
normalized noise level.

Let $d_{\rm U}$ and $d_{\rm E}$ denote the node- and edge-embedding
dimensions, respectively. The graph states are initialized as
$\mathbf n_k^{(0)}=\operatorname{LN}(\operatorname{GELU}
(\mathbf W_{\rm U}\mathbf f_k+\mathbf c_{\rm U}))$ and
$\mathbf E_{ki}^{(0)}=\operatorname{LN}(\operatorname{GELU}
(\mathbf W_{\rm E}\mathbf e_{ki}+\mathbf c_{\rm E}))$, where
$\mathbf W_{\rm U}\in\mathbb R^{d_{\rm U}\times12}$,
$\mathbf W_{\rm E}\in\mathbb R^{d_{\rm E}\times9}$,
$\mathbf c_{\rm U}\in\mathbb R^{d_{\rm U}}$, and
$\mathbf c_{\rm E}\in\mathbb R^{d_{\rm E}}$ are trainable parameters.
An initial coefficient head, shared across all ordered user pairs, maps
$[\mathbf E_{ki}^{(0)};\mathbf n_k^{(0)};\mathbf n_i^{(0)}]$ to
$\Re\{A_{ki}^{(0)}\}$ and $\Im\{A_{ki}^{(0)}\}$. Applying this head to
all $K^2$ pairs gives $\mathbf A^{(0)}\in\mathbb C^{K\times K}$ and the
initial precoder
$\hat{\mathbf V}^{(0)}=\Pi(\bar{\mathbf H}^{H}\mathbf A^{(0)})$.
The initial graph states characterize only the selected channel. The
subsequent $Q$ refinement blocks therefore incorporate the interference
generated by the current precoder. At block
$q\in\{0,\ldots,Q-1\}$, the current precoder yields the effective
channel
$\mathbf Y=\mathbf H_{\hat{\mathcal S}}\hat{\mathbf V}^{(q)}
\in\mathbb C^{K\times K}$, where the block index is omitted from the
feedback quantities for brevity. Let $P_{ki}=|Y_{ki}|^2$,
$P_{k,{\rm int}}=\sum_{i\neq k}P_{ki}$,
$\gamma_k=P_{kk}/(P_{k,{\rm int}}+\sigma^2)$, and
$\bar P=K^{-2}\sum_{k,i}P_{ki}$, and define the normalized powers
$\tilde P_{ki}=P_{ki}/\bar P$ and
$\tilde P_{k,{\rm int}}=P_{k,{\rm int}}/\bar P$. The node- and
pairwise-feedback vectors are then given as
\begin{align}
\mathbf f_k^{\rm fb}=\big[
&\log(1+\tilde P_{kk}),\,\log(1+\tilde P_{k,{\rm int}}),
\nonumber\\
&\log(1+\gamma_k),\,\log_2(1+\gamma_k)\big]^T,
\label{eq:dbf_node_feedback}\\
\mathbf e_{ki}^{\rm fb}=\big[
&\Re\{Y_{ki}\}/\sqrt{\bar P},\,\Im\{Y_{ki}\}/\sqrt{\bar P},\,
\log(1+\tilde P_{ki}),
\nonumber\\
&\log\bigl(1+P_{ki}/(P_{kk}+\sigma^2)\bigr),\,
1-\mathbbm{1}\{k=i\}\big]^T,
\label{eq:dbf_edge_feedback}
\end{align}
which describe the current desired-signal, interference, SINR, and rate
conditions of each user, and the complex effective channel, its
normalized power, and the signal/interference type of each edge,
respectively.

Each refinement block first projects the pairwise feedback as
$\mathbf r_{ki}^{(q)}=\psi_{\rm E}^{(q)}(\mathbf e_{ki}^{\rm fb})$ and
updates the edge state as
\begin{align}
\mathbf E_{ki}^{(q+1)}
=\operatorname{LN}\!\Big(
&f_{\rm E}^{(q)}\big(
[\mathbf E_{ki}^{(q)};\mathbf r_{ki}^{(q)};
\mathbf n_k^{(q)};\mathbf n_i^{(q)}]\big)
\nonumber\\
&+\operatorname{sigm}(\beta_{\rm E}^{(q)})\mathbf E_{ki}^{(q)}
+\operatorname{sigm}(\beta_{{\rm E}0}^{(q)})\mathbf E_{ki}^{(0)}
\Big),
\label{eq:dbf_edge_update}
\end{align}
where $\psi_{\rm E}^{(q)}(\cdot)$ is the feedback projection,
$f_{\rm E}^{(q)}(\cdot)$ is the shared edge-update multilayer perceptron (MLP), and
$\beta_{\rm E}^{(q)}$ and $\beta_{{\rm E}0}^{(q)}$ are trainable scalar
gates. Let $N_{\rm h}$ denote the number of attention heads, each of
width $d_{\rm h}=d_{\rm U}/N_{\rm h}$. Using the updated edge state,
head $\iota\in\{1,\ldots,N_{\rm h}\}$ computes
\begin{equation}
\begin{aligned}
\varsigma_{ki}^{(q,\iota)}
&=\bigl[f_{\rm att}^{(q)}\bigl(
[\mathbf E_{ki}^{(q+1)};\mathbf n_k^{(q)};\mathbf n_i^{(q)}]
\bigr)\bigr]_{\iota},\\
\omega_{ki}^{(q,\iota)}
&=\frac{\exp(\varsigma_{ki}^{(q,\iota)})}
{\sum_{j=1}^{K}\exp(\varsigma_{kj}^{(q,\iota)})}.
\end{aligned}
\label{eq:dbf_attention}
\end{equation}
Let $\tilde{\mathbf n}_i^{(q,\iota)}\in\mathbb R^{d_{\rm h}}$ denote the
$\iota$th partition of $\mathbf W_{\rm V}^{(q)}\mathbf n_i^{(q)}$. The
context vector of user $k$ is obtained by concatenating the head
outputs as
$\mathbf c_k^{(q)}=\Vert_{\iota=1}^{N_{\rm h}}
\sum_{i=1}^{K}\omega_{ki}^{(q,\iota)}\tilde{\mathbf n}_i^{(q,\iota)}
\in\mathbb R^{d_{\rm U}}$, where $\Vert$ denotes concatenation, and the
node state is updated as
\begin{align}
\mathbf n_k^{(q+1)}
=\operatorname{LN}\!\Big(
&f_{\rm N}^{(q)}\big(
[\mathbf n_k^{(q)};\mathbf c_k^{(q)};
\psi_{\rm N}^{(q)}(\mathbf f_k^{\rm fb})]\big)
\nonumber\\
&+\operatorname{sigm}(\beta_{\rm N}^{(q)})\mathbf n_k^{(q)}
+\operatorname{sigm}(\beta_{{\rm N}0}^{(q)})\mathbf n_k^{(0)}
\Big),
\label{eq:dbf_node_update}
\end{align}
where $\psi_{\rm N}^{(q)}(\cdot)$ is the node-feedback projection,
$f_{\rm N}^{(q)}(\cdot)$ is the shared node-update MLP, and
$\beta_{\rm N}^{(q)}$ and $\beta_{{\rm N}0}^{(q)}$ are trainable scalar
gates.
After block $q$, a block-specific coefficient head, shared across all
ordered user pairs, maps
$[\mathbf E_{ki}^{(q+1)};\mathbf n_k^{(q+1)};\mathbf n_i^{(q+1)}]$ to
the real and imaginary parts of a residual coefficient
$\Delta A_{ki}^{(q+1)}$, which form
$\Delta\mathbf A^{(q+1)}\in\mathbb C^{K\times K}$. The coefficient
matrix and precoder are then updated as
\begin{align}
\mathbf A^{(q+1)}
&=\mathbf A^{(q)}
+\operatorname{sigm}(\beta_{\rm A}^{(q)})\,\Delta\mathbf A^{(q+1)},
\label{eq:coefficient_refinement}\\
\hat{\mathbf V}^{(q+1)}
&=\Pi\bigl(\bar{\mathbf H}^{H}\mathbf A^{(q+1)}\bigr),
\nonumber
\end{align}
where $\beta_{\rm A}^{(q)}$ is a trainable scalar gate. After $Q$ blocks,
$\hat{\mathbf V}^{(Q)}$ is used as the final digital precoder.

\subsection{Joint Network}

During inference, ASelNet and DBFNet are cascaded into one joint
antenna-selection and beamforming mapping.
For a fixed number of DBFNet refinement blocks $Q$, the learned
parameter dimensions are independent of both $T_{\rm sel}$ and $K$.
Thus, altering
$T_{\rm sel}$ affects only the selected-channel dimension, whereas
altering $K$ affects the number of user nodes and the input-dependent
attention coefficients. Neither altering $T_{\rm sel}$ nor altering $K$ requires changing the learned parameter dimensions.

\subsection{Unsupervised Training of the Proposed Network}
\label{sec:training}

The proposed network is trained without antenna-selection or
beamforming labels. Since ASelNet and DBFNet solve
different but coupled parts of the joint antenna-selection and beamforming problem, we adopt a
two-stage training strategy rather than optimizing both networks
simultaneously from random initialization. Let $R_{\rm sum}$ denote the
achievable sum rate defined in Section~\ref{sec:system_model}. The
common unsupervised objective is the negative sum rate per user,
\begin{equation}
\mathcal L
=
-\frac{R_{\rm sum}}{K}.
\label{eq:unsupervised_loss}
\end{equation}

In the first training stage, only $\boldsymbol{\theta}_{\rm A}$ is
optimized. For each mini-batch, ASelNet generates the straight-through
mask $\tilde{\mathbf m}$ in \eqref{eq:straight_through}, whose forward
value activates exactly $T_{\rm sel}$ antennas while its relaxed
component provides the gradient path. The masked full-array channel is
$\widetilde{\mathbf H}
=\mathbf H\operatorname{diag}(\tilde{\mathbf m})$.
The RZF precoder is
\begin{equation}
\mathbf V_{\rm RZF}
=
\xi\,\widetilde{\mathbf H}^{H}
\left(
\widetilde{\mathbf H}\widetilde{\mathbf H}^{H}
+\frac{K\sigma^2}{P_{\rm tx}}\mathbf I_K
\right)^{-1},
\label{eq:rzf_definition}
\end{equation}
where $\xi$ ensures
$\|\mathbf V_{\rm RZF}\|_F^2=P_{\rm tx}$. The same form is used
for VRSO initialization and the RZF benchmarks with the corresponding
channel. RZF is used to evaluate antenna selection by providing
the precoder used to compute the achievable sum rate. The corresponding loss is
\begin{equation}
\mathcal L_{\rm AS}
=
-\frac{1}{K}
R_{\rm sum}
\left(
\widetilde{\mathbf H},
\mathbf V_{\rm RZF}
\right).
\label{eq:selector_loss}
\end{equation}
The relaxation temperature is gradually reduced over
$n\in\{1,\ldots,N_{\rm A}\}$ according to
\begin{equation}
\tau_n
=
\tau_{\rm start}
\left(
\frac{\tau_{\rm end}}
{\tau_{\rm start}}
\right)^{
\frac{n-1}{N_{\rm A}-1}
},
\label{eq:temperature_schedule}
\end{equation}
which provides smoother surrogate gradients early in training and
gradually sharpens the soft mask as training proceeds. After this
stage, the best validation checkpoint is restored, ASelNet is
frozen, and Gumbel perturbations are disabled.

DBFNet is then trained using the deterministic antenna subsets produced
by the frozen ASelNet. For each channel realization,
$\hat{\mathcal S}$ is obtained using \eqref{eq:asel_inference}, and the
selected channel $\mathbf H_{\hat{\mathcal S}}$ is supplied to DBFNet.
The network constructs the initial user graph and precoder and then
performs its $Q$ interference-aware refinement blocks. Only
$\boldsymbol{\theta}_{\rm B}$ is optimized in this stage. Using the
final precoder $\hat{\mathbf V}^{(Q)}$, the loss is
\begin{equation}
\mathcal L_{\rm DBF}
=
-\frac{1}{K}
R_{\rm sum}
\left(
\mathbf H_{\hat{\mathcal S}},
\hat{\mathbf V}^{(Q)}
\right).
\label{eq:dbf_loss}
\end{equation}

An additional stage that jointly fine-tunes both networks
through the straight-through mask in \eqref{eq:straight_through} was
also examined. As shown in Section~\ref{subsec:convergence}, it provides
negligible gain, and the two-stage procedure is therefore adopted.
Training uses
AdamW~\cite{loshchilov2018decoupled} with cosine learning-rate decay
and validation-based checkpoint restoration. The complete procedure is
summarized in Algorithm~\ref{alg:training}. After offline training, online inference requires only one deterministic
ASelNet forward pass followed by DBFNet and its fixed $Q$ refinement
blocks. The inference procedure is summarized in Algorithm~\ref{alg:inference}.

\begin{algorithm}[t!]
\caption{Two-Stage Unsupervised Training}
\label{alg:training}
\KwIn{Training channel distribution, $T_{\rm sel}$, $P_{\rm tx}$,
$\sigma^2$, $N_{\rm A}$, $N_{\rm B}$}
\KwOut{$\boldsymbol{\theta}_{\rm A}$,
$\boldsymbol{\theta}_{\rm B}$}

Initialize $\boldsymbol{\theta}_{\rm A}$ and
$\boldsymbol{\theta}_{\rm B}$\;

\For{$n=1,\ldots,N_{\rm A}$}{
Draw a mini-batch $\mathbf H$ and compute $\tau_n$\;

Compute ASelNet scores and construct
$\tilde{\mathbf m}$ using \eqref{eq:straight_through}\;

Form $\widetilde{\mathbf H}$ and compute
$\mathbf V_{\rm RZF}$\;

Evaluate \eqref{eq:selector_loss} and update
$\boldsymbol{\theta}_{\rm A}$\;
}

Restore and freeze $\boldsymbol{\theta}_{\rm A}$; disable Gumbel
perturbations\;

\For{$n=1,\ldots,N_{\rm B}$}{
Draw a mini-batch $\mathbf H$ and obtain
$\hat{\mathcal S}$ using \eqref{eq:asel_inference}\;

Construct $\mathbf H_{\hat{\mathcal S}}$, the user graph, and
$\hat{\mathbf V}^{(0)}$\;

\For{$q=0,\ldots,Q-1$}{
Construct the current feedback and update the user graph\;

Predict $\Delta\mathbf A^{(q+1)}$ and update
$\mathbf A^{(q+1)}$ and $\hat{\mathbf V}^{(q+1)}$\;
}

Evaluate \eqref{eq:dbf_loss} and update
$\boldsymbol{\theta}_{\rm B}$\;
}

Restore the best Stage~2 validation checkpoint\;

\Return{$\boldsymbol{\theta}_{\rm A},
\boldsymbol{\theta}_{\rm B}$}\;
\end{algorithm}

\begin{algorithm}[t!]
\caption{Inference of the Proposed GNN-Based Antenna-Selection and Beamforming Scheme}
\label{alg:inference}
\KwIn{$\mathbf H$, $T_{\rm sel}$, $P_{\rm tx}$, $\sigma^2$,
trained $\boldsymbol{\theta}_{\rm A}$ and
$\boldsymbol{\theta}_{\rm B}$}
\KwOut{$\hat{\mathcal S}$, $\hat{\mathbf V}$}

Compute the ASelNet scores and obtain
$\hat{\mathcal S}$ using \eqref{eq:asel_inference}\;

Construct $\mathbf H_{\hat{\mathcal S}}$, the user graph, and
$\hat{\mathbf V}^{(0)}$\;

\For{$q=0,\ldots,Q-1$}{
Construct the current feedback and update the user graph\;

Predict $\Delta\mathbf A^{(q+1)}$ and update
$\mathbf A^{(q+1)}$ and $\hat{\mathbf V}^{(q+1)}$\;
}

Set $\hat{\mathbf V}\leftarrow\hat{\mathbf V}^{(Q)}$\;

\Return{$\hat{\mathcal S},\hat{\mathbf V}$}\;
\end{algorithm}

\section{Computational Complexity}
\label{sec:complexity}

The implemented WMMSE and RZF solvers exploit the fact that the user
channel has rank at most $K$. For $N$ active antennas, the precoder
updates in \eqref{eq:sparse_precoder_update} and
\eqref{eq:final_wmmse_precoder} involve the inverse of an $N\times N$
matrix of the form $\mathbf H^H\boldsymbol\Lambda\mathbf H+\mathbf M$,
where $\mathbf M=\lambda_{\rm W}\mathbf D^{(r)}+\mu\mathbf I_N$
for the sparse-MM update and $\mathbf M=\mu\mathbf I_N$
for the conventional WMMSE update. This $N\times N$ inverse is not computed
explicitly. By the matrix inversion lemma,
$(\mathbf H^H\boldsymbol\Lambda\mathbf H+\mathbf M)^{-1}\mathbf H^H
=\mathbf M^{-1}\mathbf H^H(\mathbf I_K+\boldsymbol\Lambda\mathbf H
\mathbf M^{-1}\mathbf H^H)^{-1}$, so each update requires only a
$K\times K$ Gram matrix and a $K\times K$ linear system, with leading
cost
$\mathcal O(NK^2+K^3)$ per linear solve. Let $B_{\mu}$ denote the
number of such solves used by the power-control search in one WMMSE
iteration. Let $N_{\rm init}$ denote the number of independent
WMMSE initializations, and let $I_{\rm W}$ denote an upper bound on
iterations per run. WMMSE over the selected antennas therefore requires
$\mathcal O(N_{\rm init}I_{\rm W}B_{\mu}(T_{\rm sel}K^2+K^3))$, while full-array
WMMSE requires $\mathcal O(N_{\rm init}I_{\rm W}B_{\mu}(TK^2+K^3))$. RZF uses one
user-domain solve and requires
$\mathcal O(T_{\rm sel}K^2+K^3)$. For VRSO, let $N_s$, $I_s$, and
$B_{\mu,s}$ denote the retained antennas, sparse-MM iterations, and
power-control solves at pruning stage $s$, respectively. Including the
VR-based candidate reduction and final WMMSE refinement, its leading
complexity is
$\mathcal O\!\big(\sum_{s=0}^{S}I_sB_{\mu,s}(N_sK^2+K^3)
+N_{\rm init}I_{\rm W}B_{\mu}(T_{\rm sel}K^2+K^3)
+K(\bar L+1)T+T\log T\big)$, where
$N_0=T_{\rm c}>\cdots>N_S=T_{\rm sel}$ and
$\bar L=K^{-1}\sum_kL_k$. Thus, VR-guided candidate reduction lowers
the dimension of the subsequent sparse-MM updates. For WMMSE
initialized by DBFNet, $N_{\rm init}=1$, and the ASelNet--DBFNet
inference cost is added to the WMMSE cost.

For the learning-based scheme, antenna-descriptor construction requires
$\mathcal O(KT)$ operations, the $L_{\rm A}$ ASelNet graph blocks
require $\mathcal O(TL_{\rm A}d_{\rm A}^2)$, and antenna ranking
requires $\mathcal O(T\log T)$. DBFNet operates on the selected channel
over the complete user graph and has leading complexity
$\mathcal O\!\big(Q[K^2T_{\rm sel}
+K^2d_{\rm E}(d_{\rm E}+d_{\rm U})+Kd_{\rm U}^2]\big)$.
Consequently, its online cost increases approximately linearly with the
number of refinement blocks $Q$.

\section{Numerical Results and Discussion}
\label{sec:numerical_results}

\subsection{Simulation Settings}
\label{subsec:simulation_settings}

Unless otherwise stated, simulations use independently generated
NUSW channels with path-dependent VRs at $f_c=24$~GHz, following
Section~\ref{sec:systemmodel}. The default transmit and noise powers
are $10$ and $-80$~dBm, respectively. Each realization contains $50$ scatterers located
$1$--$6$~m from the user-group center, with RCS drawn uniformly from
$[-12,0]$~dBsm; each user has five
common paths and five additional paths from this scatterer pool. VR masks are generated as~in~\cite{10715712} over $4\times4$-element
sub-UPAs with target visibility fractions in $[0.05,0.15]$ and
visible-to-blocked transition probability $p_{10}\in[0.06,0.12]$.
Results are averaged over $1000$ independent realizations.
VRSO uses $T_{\rm c}=448$, $S=3$ pruning stages, $\lambda_0=0.3$, and
$\epsilon_0=10^{-3}$, with
$\lambda_{\rm W}=\lambda_0/\sqrt{P_{\rm tx}}$ and
$\epsilon_{\rm sp}=\epsilon_0P_{\rm tx}/N_s$,
where $N_s$ is the number of retained antennas in stage $s$
and $P_{\rm tx}$ is expressed in watts.
The retained antennas decrease geometrically across the stages,
with $N_s$ obtained by rounding $T_{\rm c}(T_{\rm sel}/T_{\rm c})^{s/S}$
to the nearest integer for $s=0,\ldots,S$.

ASelNet is trained for $5$ epochs, followed by $100$ epochs
of DBFNet training. Each epoch comprises $1000$ parameter updates. Training uses fresh mini-batches of $32$ channels and
$512$ fixed validation channels, with $K=16$, $T_{\rm sel}=256$,
and $P_{\rm tx}\in\{-10,0,10,20\}$~dBm.
AdamW uses zero weight decay and cosine learning-rate decay;
the initial/minimum rates are
$5\times10^{-5}/2\times10^{-6}$,
and $2\times10^{-5}/10^{-6}$ for the two stages.
The relaxation temperature decreases from $1$ to $0.08$ in
Stage~1. The rest of the parameters are summarized in
Table~\ref{tab:simulation_parameters}.

The antenna-selection benchmarks are the
maximum channel power criterion (MCPC)~\cite{Lu2025},
an instantaneous-CSI adaptation of the
highest received normalized power (HRNP) criterion~\cite{Marinello2020},
and the visibility-region criterion (VRC), which uses the same path-wise VR information as VRSO.
All selected antenna sets are evaluated using WMMSE,
yielding MCPC--WMMSE, HRNP--WMMSE, and VRC--WMMSE.
Full-array WMMSE, which activates all $T$ antennas, is included as a
performance reference. VRSO-448 and VRSO-1024 denote VRSO with
$T_{\rm c}=448$ and $T_{\rm c}=T$, respectively, and
ASelNet--DBFNet-$Q$ denotes the proposed learned scheme with $Q$
refinement blocks, evaluated for $Q\in\{4,8,12,16\}$ using each model's
own selector. ASelNet--WMMSE and ASelNet--RZF apply WMMSE and RZF to the
antenna set selected by ASelNet--DBFNet-8. Since WMMSE is
initialization-dependent, we additionally consider
ASelNet--DBFNet-8--WMMSE, in which the output of ASelNet--DBFNet-8
initializes a single WMMSE run on the same selected antenna set.
Conventional WMMSE uses $N_{\rm init}=10$ independent complex Gaussian
initial precoders, each normalized to $P_{\rm tx}$, and retains the
solution with the highest sum rate. This
procedure also applies to the final WMMSE refinement of VRSO, whereas
its sparse-MM selection uses a single RZF initialization.

\begin{table*}[!t]
\caption{Simulation Parameters and Hyperparameters}
\label{tab:simulation_parameters}
\centering
\footnotesize
\setlength{\tabcolsep}{5pt}
\renewcommand{\arraystretch}{1.0}
\resizebox{\textwidth}{!}{%
\begin{tabular}{|l|c||l|c||l|c|}
\hline
\textbf{Parameter} & \textbf{Value} &
\textbf{Parameter} & \textbf{Value} &
\textbf{Parameter} & \textbf{Value} \\
\hline
Carrier frequency & $f_c=24$~GHz &
Candidate-set size & $T_{\rm c}=448$ &
ASelNet embedding dimension & $d_{\rm A}=128$ \\
\hline
Array size & $N_x\times N_y=32\times32$ &
Base sparsity weight & $\lambda_0=0.3$ &
ASelNet graph blocks & $L_{\rm A}=3$ \\
\hline
Number of antennas & $T=1024$ &
Base smoothing parameter & $\epsilon_0=10^{-3}$ &
Neighborhood radius & $r_{\rm A}=1$ \\
\hline
Number of users & $K=16$ &
Sparse-MM tolerance & $\epsilon_{\rm conv}=10^{-2}$ &
Node/edge dimensions & $d_{\rm U}/d_{\rm E}=64/256$ \\
\hline
Selected antennas & $T_{\rm sel}=256$ &
Antenna-set stability & $N_{\rm stab}=3$ &
Attention heads & $N_{\rm h}=8$ \\
\hline
User distance & $r_k\in[3,10]$~m &
Max.\ sparse-MM iterations/stage & $50$ &
DBFNet refinement blocks & $Q\in\{4,8,12,16\}$ \\
\hline
User azimuth & $\phi_k\in[-35^\circ,35^\circ]$ &
Number of pruning stages & $S=3$ &
Antenna/node/edge features & $13/12/9$ \\
\hline
User elevation & $\vartheta_k\in[8^\circ,32^\circ]$ &
WMMSE relative sum-rate tolerance & $10^{-3}$ &
Mini-batch size & $32$ \\
\hline
Noise power & $\sigma^2=-80$~dBm &
Max.\ WMMSE iterations/run & $100$ &
Optimizer & AdamW \\
\hline
NLoS paths per user & $L_k=10$ &
Bisection tolerance/max. & $10^{-6}/60$ &
Weight decay & $0$ \\
\hline
\end{tabular}%
}
\end{table*}

\subsection{Convergence Behavior}
\label{subsec:convergence}

\begin{figure*}[!t]
\centering
\subfloat[VRSO convergence for $T_{\rm c}=448$ and
$T_{\rm c}=T$.%
\label{fig:sparse_converge}]{%
\includegraphics[width=0.315\textwidth]
{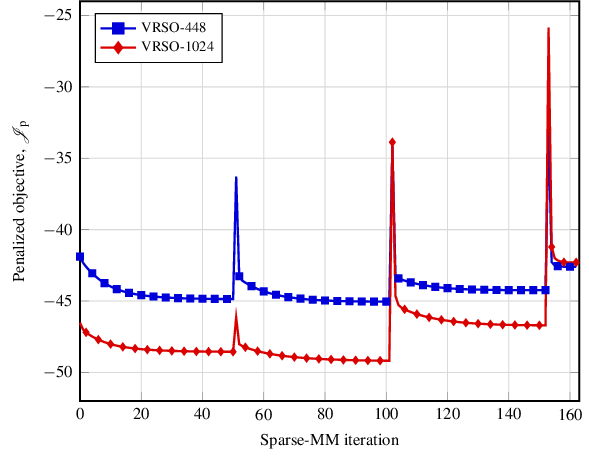}}
\hfill
\subfloat[Validation convergence of ASelNet.%
\label{fig:training_aselnet}]{%
\includegraphics[width=0.315\textwidth]
{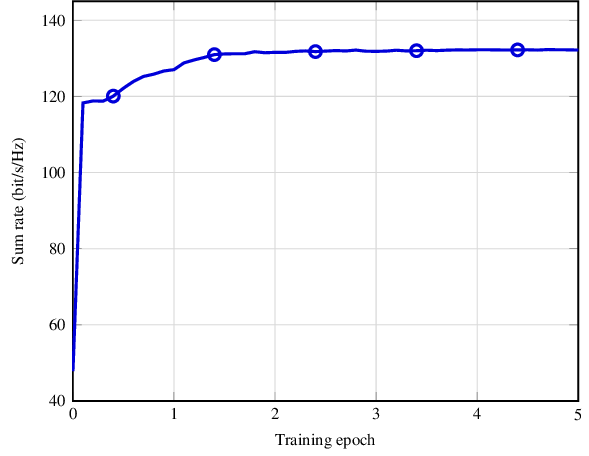}}
\hfill
\subfloat[Validation convergence of DBFNet for different values of $Q$.%
\label{fig:training_dbfnet}]{%
\includegraphics[width=0.315\textwidth]
{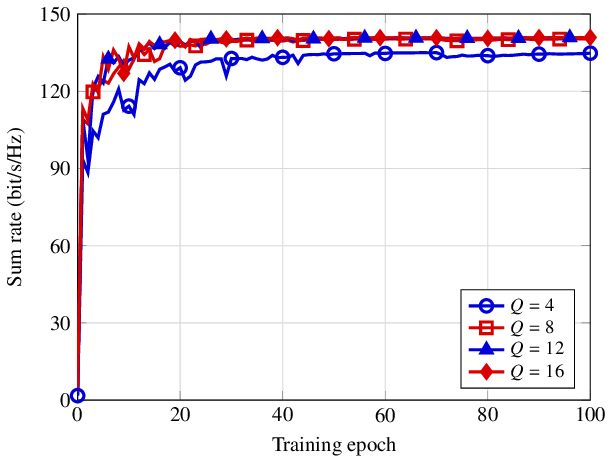}}
\caption{Convergence performance of the proposed methods:
(a)~VRSO for $K=16$, $T_{\rm sel}=256$, and $P_{\rm tx}=10$~dBm;
(b)~ASelNet for $K=16$, $T_{\rm sel}=256$, and
$P_{\rm tx}=20$~dBm; and
(c)~DBFNet (Stage~2) for different numbers of refinement blocks with
$K=16$, $T_{\rm sel}=256$, and $P_{\rm tx}=20$~dBm.}
\label{fig:convergence_performance}
\end{figure*}

Fig.~\ref{fig:sparse_converge} shows the penalized objective
$\mathcal J_{\rm p}$ versus the sparse MM--WMMSE iteration index,
averaged over $1000$ channel realizations.
Since the realizations meet the stopping rule at different
iterations, each pruning stage is plotted up to its largest iteration
count, and a realization that stops earlier keeps its final objective
value for the rest of the stage.
The objective decreases and saturates within each stage.
Across all evaluated realizations, monotonicity is guaranteed within each stage. The jumps at
stage boundaries arise from antenna pruning and the change in
$\epsilon_{\rm sp}$, so objective values are interpreted within each
stage rather than compared across stages.
VRSO-448 and VRSO-1024
require an average of $64.3$ and $71.6$ sparse-MM iterations,
respectively. Thus, candidate reduction lowers both the optimization dimension and
the observed iteration count.

Figs.~\ref{fig:training_aselnet} and
\ref{fig:training_dbfnet} show the validation convergence of
ASelNet and DBFNet, respectively. ASelNet is trained for $5$ epochs
and improves rapidly before converging under the adopted temperature
and learning-rate schedules. The validation sum rates fluctuate
initially before converging, with $Q=4$ attaining a lower rate
than the closely matched $Q=8$, $12$, and $16$ configurations.

\begin{figure}[!t]
\centering
\includegraphics[width=0.65\columnwidth]{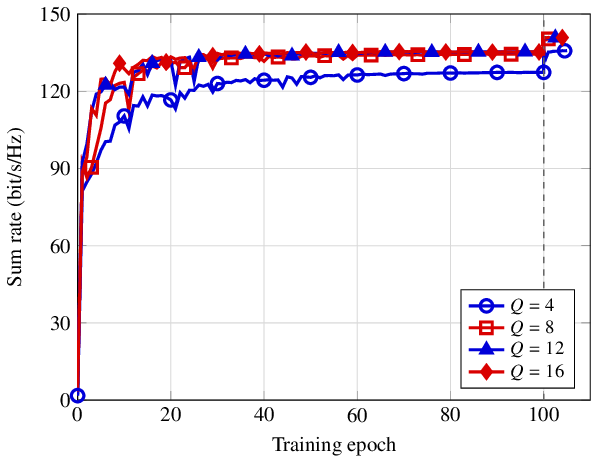}
\caption{Fine-tuning ablation with $K=16$, $T_{\rm sel}=256$, and
$P_{\rm tx}=20$~dBm: DBFNet trained on VRC-selected antennas, followed
by joint fine-tuning after the dashed line.}
\label{fig:finetune_ablation}
\end{figure}

Following the phased training in~\cite{Liu2022}, we next examine
end-to-end fine-tuning: DBFNet is first trained for $100$ epochs on
VRC-selected antennas, independently of ASelNet; ASelNet then replaces
VRC, and both networks are jointly fine-tuned for $5$ epochs through
the straight-through mask in \eqref{eq:straight_through} using the
DBFNet sum rate, with initial/minimum learning rates of
$5\times10^{-6}/5\times10^{-7}$ and a temperature decreasing from $0.2$
to $0.08$. As shown in
Fig.~\ref{fig:finetune_ablation}, replacing VRC with ASelNet raises the
sum rate by $4.0\%$--$6.7\%$ at the first validation point, before any
joint update, which also shows that DBFNet operates on the ASelNet
subsets without retraining. The subsequent joint fine-tuning adds less
than $0.2\%$, and the final rates are within $1$~bit/s/Hz of the
two-stage results in Fig.~\ref{fig:training_dbfnet}. Unlike in~\cite{Liu2022}, where the beamforming network first
operates on learned selections during joint fine-tuning, DBFNet is
trained in Stage~2 directly on the ASelNet subsets, so end-to-end
fine-tuning provides negligible benefit, and the two-stage procedure is
adopted.

\subsection{Achievable Sum-Rate Performance}
\label{subsec:rate_performance}

\begin{figure*}[!t]
\centering
\subfloat[Antenna-selection schemes.%
\label{fig:rate_ptx_antenna}]{%
\includegraphics[width=0.315\textwidth]{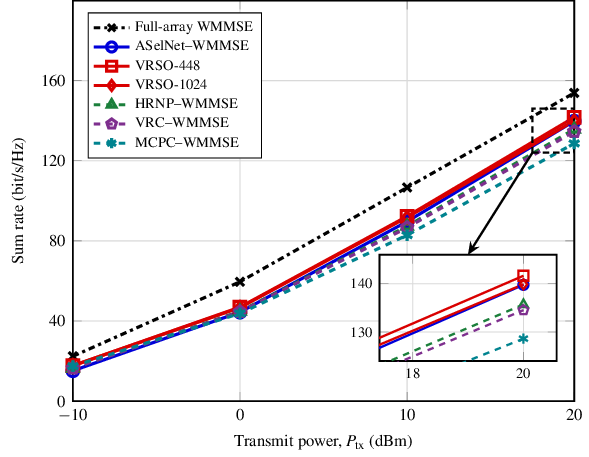}}
\hfill
\subfloat[VRSO with different numbers of pruning stages,
$T_{\rm c}=448$.%
\label{fig:rate_ptx_stages}]{%
\includegraphics[width=0.315\textwidth]{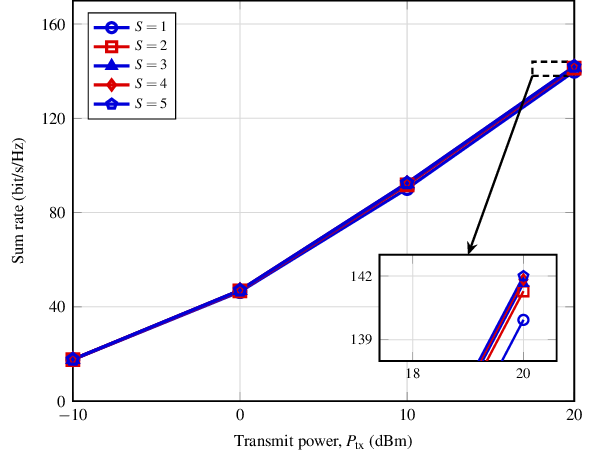}}
\hfill
\subfloat[Digital beamforming schemes.%
\label{fig:rate_ptx_beam}]{%
\includegraphics[width=0.315\textwidth]{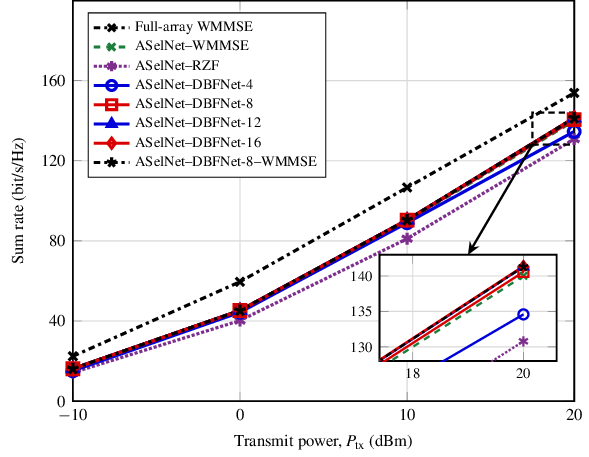}}
\caption{Achievable sum rate versus transmit power with $K=16$
and $T_{\rm sel}=256$.}
\label{fig:rate_ptx}
\end{figure*}

We first compare the antenna-selection schemes in
Fig.~\ref{fig:rate_ptx_antenna}, using the same WMMSE evaluation
procedure for every selected antenna set. VRSO achieves the
highest sum rate among these schemes over all plotted transmit
powers, while full-array WMMSE remains the performance reference.
VRSO-448 and VRSO-1024 achieve similar rates, indicating that
VR-guided candidate reduction lowers the optimization dimension
with little change in performance. Among the conventional
criteria, MCPC is competitive at low transmit power but falls
below HRNP and VRC at high power. VRC achieves rates similar to HRNP despite using
the same path-wise VR information as VRSO. The additional gain
of VRSO therefore supports jointly accounting for antenna selection
and interference management. ASelNet--WMMSE approaches VRSO
at medium and high powers, but performs below the conventional
antenna-selection benchmarks at $-10$~dBm.
Since VRSO removes antennas progressively, we next examine
the effect of the number of pruning stages in
Fig.~\ref{fig:rate_ptx_stages}. Increasing $S$ improves the sum
rate, with a more visible gain at high transmit power.
At $20$~dBm, increasing $S$ from $1$ to $3$ raises the sum rate
from approximately $139.93$ to $141.65$~bit/s/Hz, whereas
increasing it further to $5$ yields $141.99$~bit/s/Hz.
We therefore adopt $S=3$ as a
performance--complexity compromise.

Having examined antenna selection, we next compare digital
beamforming in Fig.~\ref{fig:rate_ptx_beam}.
The configurations with $Q\geq8$ achieve rates comparable to
or slightly higher than WMMSE with ten random initializations
and outperform RZF. For $Q=8$, the learned scheme and both
conventional precoders use the same antenna set, so their rate
differences reflect the precoders obtained under the respective
procedures. The gap between $Q=4$ and the deeper configurations
increases with transmit power, whereas the gains beyond $Q=8$
remain small. These results support $Q=8$ as the default setting.
Since WMMSE converges to a stationary point rather than
guaranteeing a globally optimal solution~\cite{Shi2011WMMSE},
the comparison depends on the adopted initializations and
stopping rules. Initializing WMMSE with the $Q=8$ output gives
only a small additional gain, indicating limited benefit from
further WMMSE refinement under these rules. At $20$~dBm,
VRSO-448 and ASelNet--DBFNet-8 achieve approximately $92.1\%$
and $91.4\%$ of the full-array WMMSE sum rate, respectively,
while using $75\%$ fewer active antennas and RF chains.

\begin{figure*}[!t]
\centering
\subfloat[Antenna-selection schemes versus $T_{\rm sel}$.%
\label{fig:rate_tsel}]{%
\includegraphics[width=0.315\textwidth]{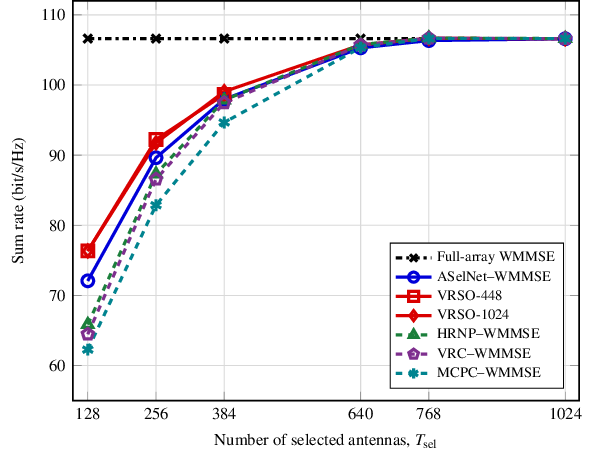}}
\hfill
\subfloat[ASelNet--DBFNet versus $T_{\rm sel}$.%
\label{fig:rate_tsel_dbf}]{%
\includegraphics[width=0.315\textwidth]{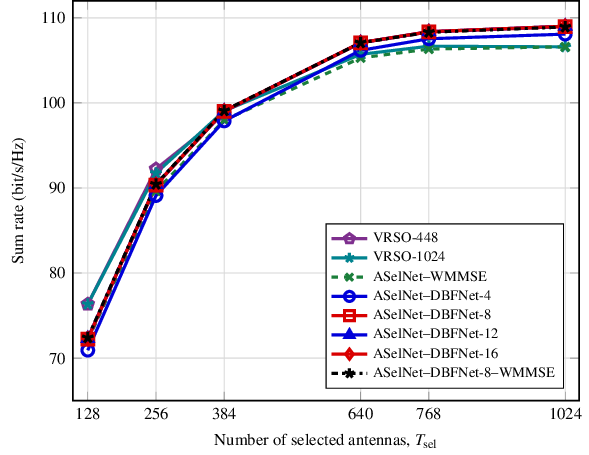}}
\hfill
\subfloat[Joint schemes and benchmarks versus $K$,
$T_{\rm sel}=256$.%
\label{fig:rate_users}]{%
\includegraphics[width=0.315\textwidth]{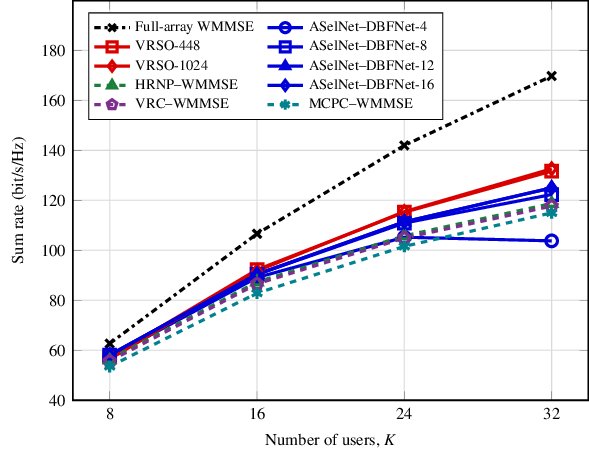}}
\caption{Achievable sum rate with $P_{\rm tx}=10$~dBm versus
(a), (b) the number of selected antennas with $K=16$, and
(c) the number of users. The ASelNet--DBFNet models are trained
at $K=16$ and $T_{\rm sel}=256$ and evaluated at the other
values without retraining.}
\label{fig:rate_tsel_K}
\end{figure*}

The preceding comparisons use $T_{\rm sel}=256$.
Fig.~\ref{fig:rate_tsel} next examines how performance changes
with the number of selected antennas. The advantage of VRSO over MCPC,
HRNP, and VRC is largest at $T_{\rm sel}=128$, where the gain
is approximately $16\%$--$23\%$, and decreases as
$T_{\rm sel}$ increases. VRSO-448 is evaluated only at
$T_{\rm sel}\in\{128,256,384\}$ because
$T_{\rm sel}\leq T_{\rm c}$ is required; comparisons involving
this configuration are restricted to these points.
ASelNet--WMMSE follows the same increasing trend, although
ASelNet is trained only at $T_{\rm sel}=256$.
While Fig.~\ref{fig:rate_tsel} evaluates the selected antenna
sets using WMMSE, Fig.~\ref{fig:rate_tsel_dbf} extends the comparison
to the complete ASelNet--DBFNet scheme. The configurations with
$Q\geq8$ remain competitive with ASelNet--WMMSE at small
$T_{\rm sel}$ and achieve higher rates as more antennas are
selected. VRSO performs better when few antennas
are active, whereas the learned schemes with $Q\geq8$ exceed
VRSO-1024 at large $T_{\rm sel}$. At $T_{\rm sel}=T$, all
methods use the same full array, and the remaining differences
arise from the digital precoders. These results
demonstrate that the learned networks operate at unseen
$T_{\rm sel}$ values without retraining.

\begin{figure}[!t]
\centering
\includegraphics[width=0.7\columnwidth]{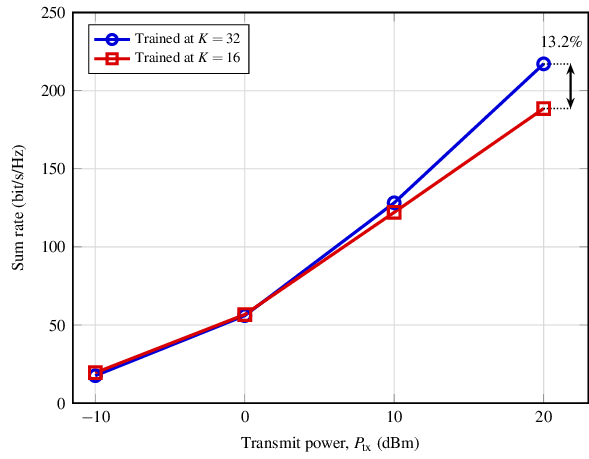}
\caption{User-count generalization of DBFNet with $Q=8$
at $K=32$ and $T_{\rm sel}=256$: model trained at $K=16$
and transferred without retraining versus model trained at $K=32$.}
\label{fig:generalization_users}
\end{figure}

Having varied the antenna count, we next evaluate the same
trained networks with different numbers of users in
Fig.~\ref{fig:rate_users}. VRSO maintains an advantage over the
conventional antenna-selection benchmarks, with the gap increasing
over the plotted user counts. The learned models with $Q\geq8$ achieve competitive
rates at user counts different from the training value $K=16$.
In contrast, $Q=4$ shows a pronounced performance loss at
$K=32$, where $Q=12$ and $Q=16$ also improve on $Q=8$.
Together with Fig.~\ref{fig:rate_ptx_beam}, these results
indicate that additional refinement blocks can be beneficial
at higher transmit powers and larger user counts.
To further examine the effect of the training user count,
Fig.~\ref{fig:generalization_users} compares the $Q=8$ model
transferred from $K=16$ with a model trained directly at
$K=32$. At higher transmit powers, the model trained at
$K=32$ outperforms the transferred model. Relative to the
model trained at $K=32$, the transferred model has a rate loss
of approximately $5\%$ at $10$~dBm and $13.2\%$ at $20$~dBm.
At low transmit power, the transferred model performs similarly
to the model trained at $K=32$. These results show that the
same trained model can serve more users without
retraining, while maintaining competitive sum rates.

\subsection{Execution Time Comparison}
\label{subsec:complexity_performance}

\begin{table}[!t]
\caption{Average Online Execution Time}
\label{tab:complexity_runtime}
\centering
\scriptsize
\setlength{\tabcolsep}{3pt}
\renewcommand{\arraystretch}{1.05}
\begin{tabular}{lr|lr}
\toprule
\textbf{Scheme} & \textbf{Time (ms)} & \textbf{Scheme} & \textbf{Time (ms)} \\
\midrule
VRSO-448          & $1947.29$ & ASelNet--DBFNet-12 & $17.84$ \\
VRSO-1024         & $2216.81$ & ASelNet--DBFNet-16 & $22.72$ \\
ASelNet--DBFNet-4 & $7.91$    & MCPC--WMMSE        & $1335.95$ \\
ASelNet--DBFNet-8 & $12.84$   & HRNP--WMMSE        & $1333.74$ \\
ASelNet--DBFNet-8--WMMSE & $77.42$ & VRC--WMMSE & $1334.37$ \\
\bottomrule
\end{tabular}
\end{table}

Table~\ref{tab:complexity_runtime} compares the average online
execution times at $K=16$, $T_{\rm sel}=256$, and $P_{\rm tx}=10$~dBm.
All schemes are implemented in PyTorch and run with batch size one
on the same workstation (Intel Core Ultra 7 265K, NVIDIA RTX 5070 Ti
16-GB graphics processing unit (GPU), 64~GB random-access memory (RAM)) with CUDA synchronization, including the actual
stopping behavior of the iterative methods. VR-guided
candidate reduction lowers the VRSO execution time by approximately
$12\%$; the remaining cost stems from the sparse-MM stages that
produce the sum-rate gains of VRSO. In contrast, with a fixed sequence of graph operations,
ASelNet--DBFNet-8 requires only $12.84$~ms, approximately $152$ and $104$
times faster than VRSO-448 and HRNP--WMMSE, respectively, and its execution
time grows approximately linearly with $Q$.
WMMSE refinement of the $Q=8$ output adds $64.58$~ms.

\section{Conclusion}
\label{sec:conclusion}

This paper studied joint antenna selection and digital beamforming for
multiuser near-field XL-MIMO systems. VRSO combines path-wise VR-guided
candidate reduction with sparse MM--WMMSE optimization and progressive
antenna pruning. The fully unsupervised ASelNet--DBFNet framework selects
antennas through gated message passing on a local UPA graph and refines
a user-domain precoder using desired-signal, interference, and SINR
feedback. Numerical results show that VRSO generally outperforms
conventional antenna-selection benchmarks, especially with few active
antennas, while candidate reduction lowers its execution time.
ASelNet--DBFNet achieves competitive performance and, with $Q=8$, runs
approximately $152$ times faster than VRSO-448 under the reported
execution-time setting. Extending these schemes beyond the assumed
perfect CSI and VR information to imperfect estimates, including
channel-acquisition overhead, is a direction for future work.

\bibliographystyle{IEEEtran}
\bibliography{references}

\end{document}